\documentclass[aps,prb,reprint,floatfix,superscriptaddress,amsmath,amssymb]{revtex4-2}
\usepackage[english]{babel}
\usepackage[utf8]{inputenc}
\usepackage[T2A]{fontenc}
\usepackage{hyperref, xcolor, graphicx}
\usepackage{amsfonts, amssymb, amsmath, mathtools}
\usepackage{subcaption}
\usepackage{siunitx}
\usepackage{tikz}
\usepackage{calc}
\usepackage{ragged2e}

\usepackage{float}

\hypersetup{
	colorlinks=true,
	linkcolor=black,
	citecolor=blue,   
	urlcolor=blue,
}

\usepackage{bibunits}
\defaultbibliography{main.bib}

\defaultbibliographystyle{apsrev4-2}
\begin{document}
\title{{Field-induced spin reorientation and terahertz dynamics in the type-II antiferromagnet NiO}}
\author{N.I.\ Gribova}
    \email{gribova.ni@phystech.edu}
    \affiliation{Abrikosov Center for Theoretical Physics, Moscow Institute of Physics and Technology, 9, Institutsky per, Dolgoprudny 141701, Russia}
\author{A.K.\ Zvezdin}
    \affiliation{MIREA – Russian Technological University, 119454, Moscow, Russia}
    \affiliation{Prokhorov General Physics Institute, Russian Academy of Sciences, 119991 Moscow, Russia}
    \affiliation{Amirkhanov Institute of Physics, Dagestan Federal Research Center,
Russian Academy of Sciences, 367003 Makhachkala, Russia}

\date{\today}
\begin{abstract}
Triggering giant-angle spin dynamics and persistent N\'eel-vector
reorientation across magnetocrystalline anisotropy barriers in the
easy-plane antiferromagnet NiO is investigated within a uniform
two-sublattice description. We show that a static magnetic field
applied along an easy axis substantially reduces the energy barrier
for spin reorientation while preserving the local stability of the
initial magnetic state. Under these conditions, picosecond terahertz
magnetic pulses induce switching between distinct magnetic
orientations through two different mechanisms. Pulses polarized
parallel to the static field modulate the energy barrier and amplify
initial spin deviations, whereas perpendicularly polarized pulses
directly initiate spin motion without an initial perturbation.
For the considered excitation conditions, transverse driving reduces
the magnetic pulse amplitude required for switching by nearly an
order of magnitude. These results establish a route toward efficient
ultrafast control of antiferromagnetic order by combining a static
magnetic bias with polarization-selective terahertz excitation.
\end{abstract}

\maketitle

\begin{bibunit}

\section{Introduction}
\label{sec:introduction}

Compensated antiferromagnets offer a route to ultrafast magnetic state
manipulation on picosecond timescales, overcoming the gigahertz speed
limits of conventional ferromagnets~\cite{jungwirth2016,baltz2018}.
In exchange-dominated antiferromagnets, strong intersublattice exchange
pushes natural spin resonances into the terahertz (THz) range while keeping
magnetocrystalline anisotropy barriers relatively low~\cite{turov1965,akhiezer1968,andreev1980,turov2001}.
Nickel oxide (NiO) has emerged as a leading room-temperature insulating
platform for this effort because it supports efficient spin-current
transmission~\cite{wang2014}, long-range magnon transport~\cite{lee2021,qiu2025},
electrical switching~\cite{meer2023,schippers2022}, and tunable magnon
resonances~\cite{tiwari2026}.

The equilibrium magnetic structure of NiO was established by classic
neutron diffraction, crystallographic, and magnetic torque
experiments~\cite{rooksby1948,shull1951,greenwald1951,kondoh1958,roth1960,kondoh1960},
supported by early theory of its superexchange interactions~\cite{gubanov1980}
and multidomain symmetry~\cite{yamada1963,yamada1966theory,yamada1966experiment,pomjakushin2024}.
Below its ordering temperature, strong easy-plane anisotropy confines the
N\'eel vector to a trigonal plane where weak sixfold anisotropy defines
three equivalent easy axes~\cite{weber2003}, while the collective magnon
excitations of this ordered state were mapped by optical and neutron
spectroscopy~\cite{uchida1967,bartel1971,hutchings1972}.
In the classical static picture, a steady magnetic field applied along an
easy axis favors reorientation of the N\'eel vector toward the direction
perpendicular to the applied field, driving an equilibrium spin-flop
transition~\cite{kittel1951,nagamiya1951,nagamiya1955,kanamori1955,machado2017}.
However, the static spin-flop transition characterizes equilibrium states
under slowly varying fields, whereas ultrafast switching between equivalent
easy axes requires driving the N\'eel vector dynamically across anisotropy
barriers on a picosecond timescale~\cite{chirac2020,gribova2026apl}.

Modern ultrafast techniques have opened direct access to such short
timescales through femtosecond optical excitation and intense THz
transients~\cite{duong2004,satoh2010,rubano2010,kampfrath2011,kanda2011}.
In NiO and related transition-metal monoxides, THz magnetic fields couple
directly to spin resonances via the Zeeman interaction~\cite{baierl2016,gumarilang2024,gribova2026prb},
while distinct THz torque pathways have also been identified in other
compensated antiferromagnets~\cite{dubrovin2025mnau,dubrovin2026cr}.
Recent experiments in NiO have further revealed strongly nonlinear spin
motion in high magnetic fields~\cite{stremoukhov2024}, domain-wall-mediated
magnon coupling~\cite{bossini2021}, coupled charge and spin
dynamics~\cite{gillmeister2020}, ultrafast spin-current generation~\cite{qiu2021,rongione2023},
and spin-lattice interactions~\cite{shi2024}. Building on these advances
in nonlinear THz magnonics, a key problem is how a short THz pulse can
trigger persistent, large-angle reorientation between neighboring anisotropy
minima when a static bias holds the system below its local instability
threshold.

The central idea of this work is to combine a subcritical static
longitudinal magnetic field with a picosecond THz pulse in a single-domain
model of NiO. The static bias partially lowers the sixfold anisotropy
barrier separating adjacent easy axes while keeping the initial state
locally stable, and the THz transient provides the impulse needed to cross
the remaining barrier. Depending on the polarization of the THz magnetic
field relative to the static bias, reorientation proceeds through two
distinct physical mechanisms. A longitudinal pulse modulates the potential
curvature symmetrically and relies on parametric amplification of a small
initial perturbation, whereas a transverse pulse breaks reflection symmetry
and exerts a direct Zeeman torque from rest. Contrasting both pulsed
regimes with a slow longitudinal field ramp separates genuine dynamical
barrier crossing from quasi-static instability within a reduced
two-sublattice description that eliminates small exchange canting while
retaining both in-plane and out-of-plane magnon modes~\cite{andreev1980,turov2001,wang2018}.

\begin{figure}[htbp]
    \centering
\includegraphics[width=0.45\textwidth]{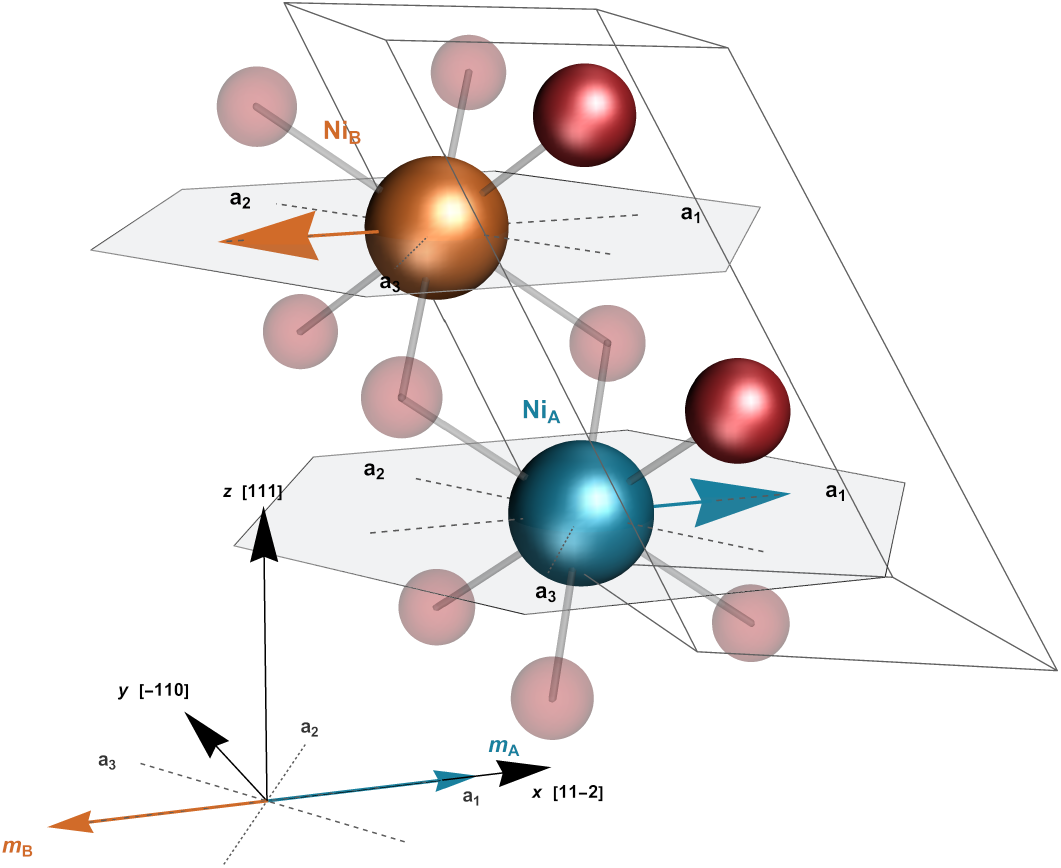}
    \caption{{Magnetic unit cell and initial N\'eel-vector orientation of AFM-II NiO. The Ni moments are antiparallel in adjacent $(111)$ planes. The longitudinal field $H_0$ is applied along the initial in-plane easy axis $x$, with $H_0<H_c$.}}
\label{fig:unit_cell}
\end{figure}

\section{Results}
\label{sec:results}

We consider a single uniform antiferromagnetic domain of NiO in the type-II
(AFM-II) state, where ferromagnetically ordered $\mathrm{Ni}^{2+}$ spins
within $(111)$ planes alternate antiparallel along $[111]$. Describing
the two magnetic sublattices $A$ and $B$ by unit vectors $\bm m_A$ and
$\bm m_B$, we introduce the normalized net magnetization and N\'eel vector,
\begin{equation}
\bm m=\frac{\bm m_A+\bm m_B}{2},\qquad
\bm l=\frac{\bm m_A-\bm m_B}{2}.
\label{eq:order}
\end{equation}
Because $|\bm m_A|=|\bm m_B|=1$, these vectors satisfy the exact kinematic
identities $\bm m\cdot\bm l=0$ and $m^2+l^2=1$. Strong antiferromagnetic
exchange restricts the canting to $|\bm m|\ll1$, so that $|\bm l|\simeq1$.
As illustrated in Fig.~\ref{fig:unit_cell}, we choose an orthonormal
coordinate frame with $x\parallel[11\bar2]$ along the initial in-plane easy
axis, $y\parallel[\bar110]$, and $z\parallel[111]$ normal to the $(111)$
easy plane. To leading order in the sublattice canting, the N\'eel vector is
parameterized as
\begin{equation}
\bm l=(\sin\vartheta\cos\varphi,\,
\sin\vartheta\sin\varphi,\,\cos\vartheta),
\label{eq:neelangles}
\end{equation}
where $\vartheta$ is the polar angle measured from $z$ and $\varphi$ is the
azimuthal angle measured from $x$. In the unperturbed state, both sublattice
moments lie in the $(111)$ plane with $\bm l\parallel x$ ($\vartheta=\pi/2$,
$\varphi=0$), parallel to the static longitudinal bias $H_0<H_c$ shown in
Fig.~\ref{fig:unit_cell}. The crystallographic and magnetic symmetry invariants
underlying this geometry are detailed in Supplemental Material,
Sec.~\ref{app:nio_symmetry}.

To describe spin reorientation driven by an in-plane magnetic field
$\bm H(t)=[H_x(t),H_y(t),0]$, where $H_x$ and $H_y$ denote the longitudinal
and transverse components, we work in the strong-exchange, low-frequency
regime. In this limit, the small sublattice canting adiabatically follows
the N\'eel-vector dynamics and can be eliminated. In Supplemental Material Sec.~\ref{app:derivation}, its smallness along all simulated
trajectories is shown.
This reduction yields the effective N\'eel-vector Lagrangian and Rayleigh
dissipation function~\cite{andreev1980,zvezdin2020febo3},
\begin{align}
\mathcal L_{\mathrm{eff}}={}&
\frac{\chi_\perp}{2\gamma^2}
\left[(\sin\vartheta\dot\varphi
+\gamma\cos\vartheta A)^2
+(\dot\vartheta+\gamma B)^2\right]-U_A,
\label{eq:leff}\\
\mathcal R_{\mathrm{eff}}={}&
\frac{\chi_\perp\Gamma}{2\gamma^2}
(\dot\vartheta^2+\sin^2\vartheta\dot\varphi^2),
\qquad\Gamma=\alpha\omega_{\mathrm{Ex}},
\label{eq:reff}
\end{align}
where $A=H_x\cos\varphi+H_y\sin\varphi$ and $B=H_x\sin\varphi-H_y\cos\varphi$
are the in-plane field projections, $\chi_\perp$ is the transverse magnetic
susceptibility, $\gamma>0$ is the gyromagnetic ratio, $\alpha$ is the
dimensionless sublattice Gilbert damping parameter, and $\omega_{\mathrm{Ex}}$
is the exchange angular frequency. The exchange enhancement in
$\Gamma=\alpha\omega_{\mathrm{Ex}}$ follows directly from the two-sublattice
Gilbert functional. Here $\alpha$ serves as an effective phenomenological
damping parameter rather than an assignment to a specific microscopic
relaxation channel~\cite{moriyama2019}. The magnetocrystalline anisotropy
energy density takes the form
\begin{equation}
U_A=K_{\mathrm{out}}\cos^2\vartheta
-K_{\mathrm{in}}\sin^6\vartheta\cos6\varphi,
\label{eq:anis}
\end{equation}
where $K_{\mathrm{out}}>0$ confines $\bm l$ to the $(111)$ plane and
$K_{\mathrm{in}}>0$ represents the leading sixfold in-plane anisotropy allowed
by symmetry for the three equivalent $S$-domain spin
axes~\cite{yamada1966theory,turov2001}. At $\bm H=0$, Eq.~\eqref{eq:anis}
produces six degenerate easy directions $\varphi=n\pi/3$ ($n=0,\dots,5$).

Excluding the canting also generates an effective magnetic energy
contribution, resulting in the instantaneous potential
\begin{equation}
U_{\mathrm{eff}}=U_A-\frac{\chi_\perp}{2}
\left[H^2-(\bm H\cdot\bm l)^2\right],
\label{eq:ueff}
\end{equation}
with $H=|\bm H|$ (see Supplemental Material, Sec.~\ref{app:derivation} for the
full derivation from the two-sublattice Berry phase and Gilbert dissipation).
Because $\chi_\perp>0$, the field-induced term is negative and lowers the
energy most strongly when $\bm l\perp\bm H$, where sublattice canting
induces the largest net magnetization along $\bm H$.

\setcounter{figure}{1}
\begin{figure*}[htb!]
\centering
\includegraphics[width=0.97\linewidth]{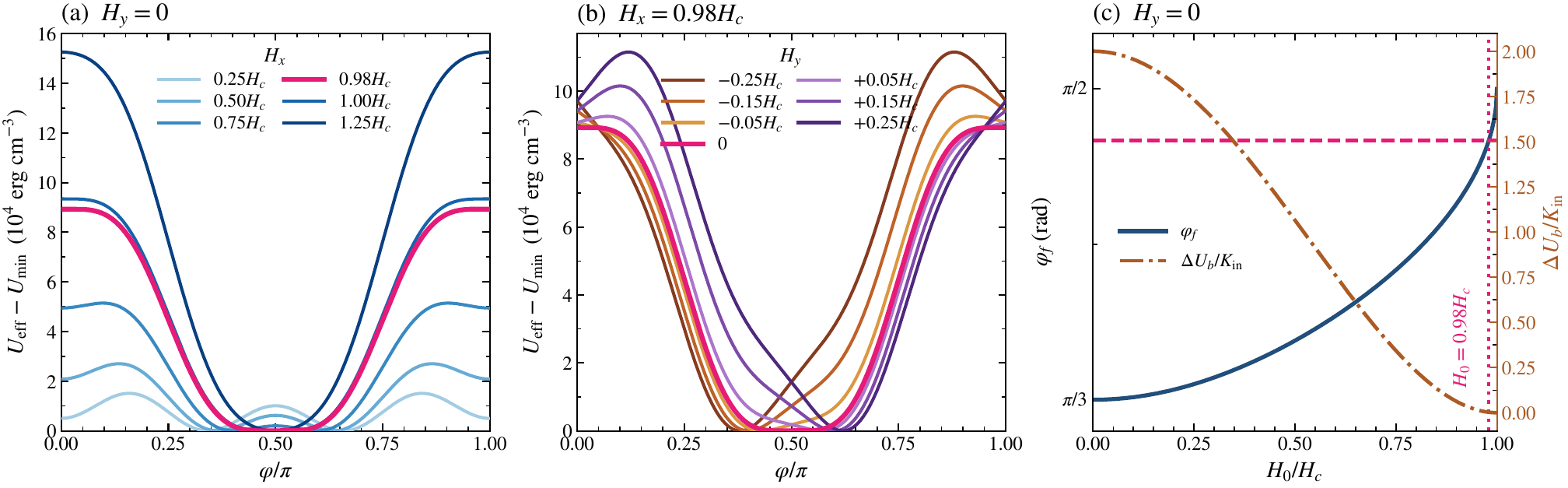}
\caption{\justifying{Static in-plane effective potential of NiO evaluated at
$\vartheta=\pi/2$.
(a) Potential $U_{\mathrm{eff}}(\varphi)-U_{\mathrm{eff}}(\varphi_f)$ for several longitudinal fields
$H_x$ at $H_y=0$, illustrating the flattening of the initial well at
$\varphi=0$ and the disappearance of the barrier at $H_x=H_c$.
(b) Potential for positive and negative transverse fields $H_y$ at fixed
longitudinal bias $H_x=0.98H_c$, showing that $H_y\neq0$ breaks the
reflection symmetry and makes the energy barriers on the two sides of the
initial state unequal. Each curve corresponds to constant field components;
during a THz pulse, the instantaneous field $[H_x(t),H_y(t)]$ selects a
time-dependent potential from this static family.
(c) Position $\varphi_f$ of the neighboring positive-angle minimum and
normalized barrier height $\Delta U_b/K_{\mathrm{in}}$ relative to
$\varphi=0$ as functions of $H_0/H_c$. The vertical dashed line marks the
operating bias $H_0=0.98H_c$. Energy axes in (a) and (b) are in
$10^4$~erg\,cm$^{-3}$.}}
\label{fig:figure2}
\end{figure*}

Before solving the full dynamics, it is instructive to examine how an applied
field reshapes the static in-plane energy landscape $U_{\mathrm{eff}}(\pi/2,\varphi)$,
summarized in Fig.~\ref{fig:figure2}. For a static longitudinal field $H_x=H_0$
and $H_y=0$, the curvature of Eq.~\eqref{eq:ueff} at $\varphi=0$ is
$\partial^2U_{\mathrm{eff}}/\partial\varphi^2|_{\varphi=0}=36K_{\mathrm{in}}-\chi_\perp H_0^2$,
which vanishes at the local-instability field
\begin{equation}
H_c=6\sqrt{\frac{K_{\mathrm{in}}}{\chi_\perp}}.
\label{eq:scales}
\end{equation}
At zero field, $H_c$ sets the in-plane soft-mode resonance frequency via
$\omega_{\parallel}=\gamma H_c$. Under
longitudinal bias, it marks the threshold at which the aligned orientation
$\varphi=0$ loses local stability (note that $H_c$ is a single-domain
instability scale rather than the measured thermodynamic spin-flop field).
For $0\le H_0<H_c$, the initial minimum remains metastable local minimum and is separated
from the adjacent field-favored minimum $\varphi_f$ by a saddle point at
$\varphi_b$, given by (Supplemental Material, Sec.~\ref{app:derivation})
\begin{equation}
\varphi_b=\frac12\arcsin\left[
\frac{\sqrt3}{2}\sqrt{1-\frac{H_0^2}{H_c^2}}\right],
\qquad \varphi_f=\frac{\pi}{2}-\varphi_b,
\label{eq:biasangles}
\end{equation}
with a barrier height relative to $\varphi=0$ of
\begin{equation}
\Delta U_b=K_{\mathrm{in}}\left[
1-9\frac{H_0^2}{H_c^2}
+\left(1+3\frac{H_0^2}{H_c^2}\right)^{3/2}\right].
\label{eq:biasbarrier}
\end{equation}
As shown in Figs.~\ref{fig:figure2}(a) and~\ref{fig:figure2}(c), increasing
$H_0$ softens the potential well at $\varphi=0$, reduces $\Delta U_b$
monotonically to zero as $H_0\to H_c$, and shifts the neighboring equilibrium
angle $\varphi_f$ continuously from $\pi/3$ ($60^\circ$) at $H_0=0$ toward
$\pi/2$ ($90^\circ$) at $H_0=H_c$. Adding a nonzero transverse component
$H_y\neq0$ at fixed longitudinal bias $H_x=0.98H_c$ breaks the
$\varphi\leftrightarrow-\varphi$ reflection symmetry and tilts the potential,
rendering the escape barriers on opposite sides of $\varphi=0$ unequal
[Fig.~\ref{fig:figure2}(b)]. Consequently, while a static or slow field must
reach $H_c$ to eliminate the local barrier completely, a time-dependent
terahertz pulse $[H_x(t),H_y(t)]$ dynamically modulates the instantaneous
potential within this family and can drive trajectories across the saddle
even when the static bias remains below $H_c$.

To follow these trajectories quantitatively, we exploit the strong easy-plane
anisotropy ($K_{\mathrm{out}}\gg K_{\mathrm{in}}$) and expand the polar angle
around the $(111)$ plane as $\vartheta(t)=\pi/2+\vartheta_1(t)$ with
$|\vartheta_1|\ll1$, while retaining the full nonlinear dependence on the
in-plane angle $\varphi(t)$ so that large-angle rotations across anisotropy
barriers are captured without approximation. Expanding $\mathcal L_{\mathrm{eff}}$
to second order in $\vartheta_1$ and $\mathcal R_{\mathrm{eff}}$ to quadratic
order in velocities (Supplemental Material, Sec.~\ref{app:derivation}) yields
the coupled equations of motion
\begin{align}
\ddot\varphi+\Gamma\dot\varphi
&+\frac{6\gamma^2K_{\mathrm{in}}}{\chi_\perp}\sin6\varphi
-\gamma^2AB-2\gamma A\dot\vartheta_1
\nonumber\\
&-\gamma\vartheta_1
 (\dot H_x\cos\varphi+\dot H_y\sin\varphi)=0,
\label{eq:smallphi}\\
\ddot\vartheta_1+\Gamma\dot\vartheta_1
&+\left[\dot\varphi^2+
\frac{\gamma^2}{\chi_\perp}
 (2K_{\mathrm{out}}+6K_{\mathrm{in}}\cos6\varphi)
-\gamma^2A^2\right]\vartheta_1
\nonumber\\
&=-\gamma\left(\dot H_x\sin\varphi
-\dot H_y\cos\varphi+2A\dot\varphi\right),
\label{eq:smalltheta}
\end{align}
where overdots denote derivatives with respect to physical time. Although $|\vartheta_1|\ll1$, the out-of-plane motion cannot generally be neglected. In the presence of a nonzero field projection $A$, in-plane rotation drives out-of-plane motion through the term $-2\gamma A\dot\varphi$ in Eq.~\eqref{eq:smalltheta}, in addition to the direct excitation by the time-dependent magnetic field. The resulting out-of-plane motion, in turn, affects the in-plane rotation through the term $-2\gamma A\dot\vartheta_1$ in Eq.~\eqref{eq:smallphi}. The validity of $|\vartheta_1|\ll1$ is verified
directly in all numerical simulations below.

\begin{figure*}[t]
\centering
\includegraphics[width=0.8\linewidth]{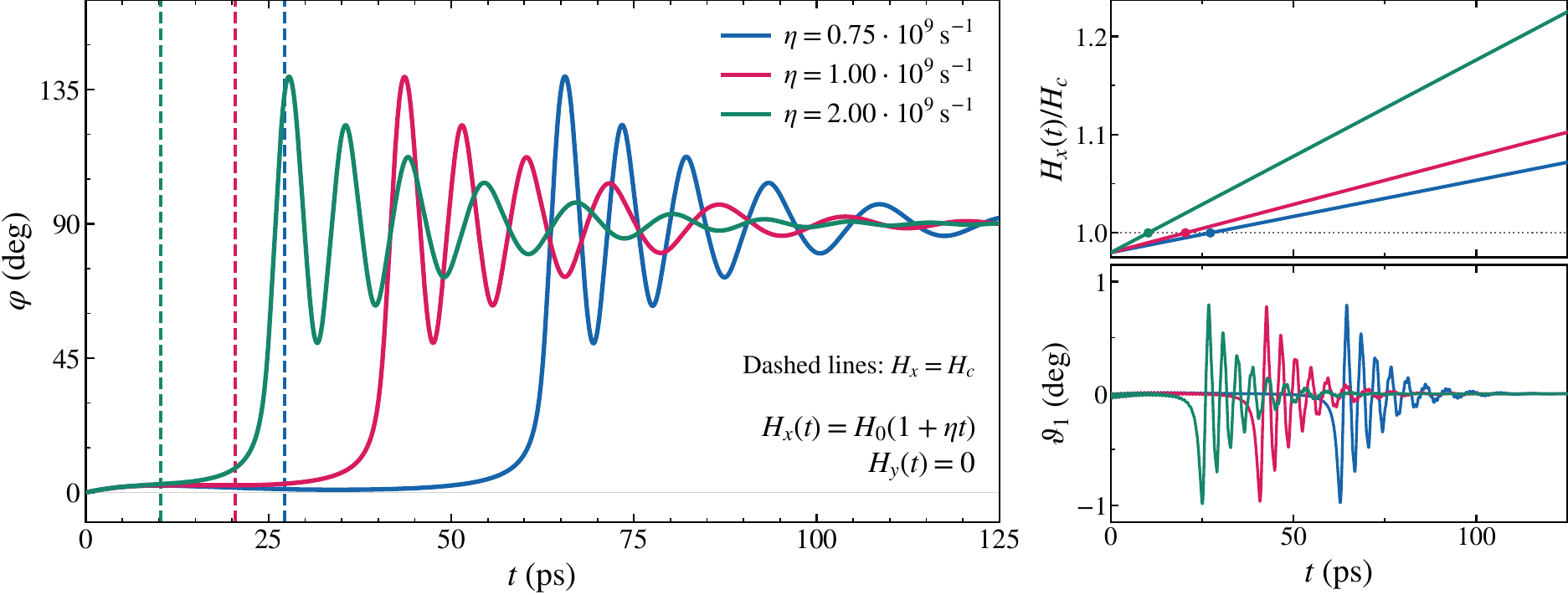}
\caption{\justifying{(a) In-plane N\'eel-vector dynamics driven by a linearly increasing
longitudinal magnetic field with $H_0=0.98H_c$ and $H_y=0$
for three ramp rates $\eta$.
Vertical dashed lines mark the loss of static stability at $H_x=H_c$.
(b) Corresponding magnetic-field ramps.
(c) Out-of-plane N\'eel-vector dynamics.}}
\label{fig:linear_ramp}
\end{figure*}

For the numerical integration of Eqs.~\eqref{eq:smallphi} and
\eqref{eq:smalltheta}, we adopt experimental parameters representative of
NiO: zero-field in-plane and out-of-plane magnon frequencies
$f_{\parallel}=0.140$~THz and $f_{\perp}=1.070$~THz~\cite{satoh2010},
$g=2.18$, exchange-field scale
$\omega_{\mathrm{Ex}}/\gamma=9.684\times10^6$~Oe~\cite{rezende2016}, cubic
lattice constant $a\simeq4.177$~\AA~\cite{noguchi1999}, and $\mathrm{Ni}^{2+}$
magnetic moment $\mu_{\mathrm{Ni}}=1.90\,\mu_{\mathrm B}$~\cite{cheetham1983}.
These inputs yield
$\gamma=g\mu_{\mathrm B}/\hbar=1.917\times10^{-5}$~rad\,ps$^{-1}$\,Oe$^{-1}$,
sublattice magnetization $m_0=2\mu_{\mathrm{Ni}}/a^3=483.6$~emu\,cm$^{-3}$,
and transverse susceptibility
$\chi_\perp=2m_0/(\omega_{\mathrm{Ex}}/\gamma)=9.99\times10^{-5}$. From
$f_{\parallel}$ and $f_{\perp}$ we obtain $H_c=4.59\times10^4$~Oe,
$K_{\mathrm{in}}=5.84\times10^3$~erg\,cm$^{-3}$, and
$K_{\mathrm{out}}=6.12\times10^6$~erg\,cm$^{-3}$. Using the reported NiO
resonance linewidth $\Delta f=18$~GHz~\cite{khymyn2017} gives
$\Gamma=2\pi\Delta f=0.1131$~ps$^{-1}$ and
$\alpha=\Gamma/\omega_{\mathrm{Ex}}=6.09\times10^{-4}$, which is consistent
in order of magnitude with reported Gilbert damping values in
NiO~\cite{moriyama2019,moriyama2020}. In what follows, we use this
single-domain parameter set to compare three field-driven reorientation
protocols: a slowly increasing longitudinal ramp that removes the local
barrier (Sec.~\ref{sec:linear_ramp}), a finite longitudinal terahertz pulse
that transiently lowers the barrier under subcritical bias
(Sec.~\ref{spin_flop}), and a finite transverse terahertz pulse that tilts
the potential and initiates switching directly from rest
(Sec.~\ref{hy_section}).

\begin{figure*}[t]
\centering
\includegraphics[width=0.57\linewidth]{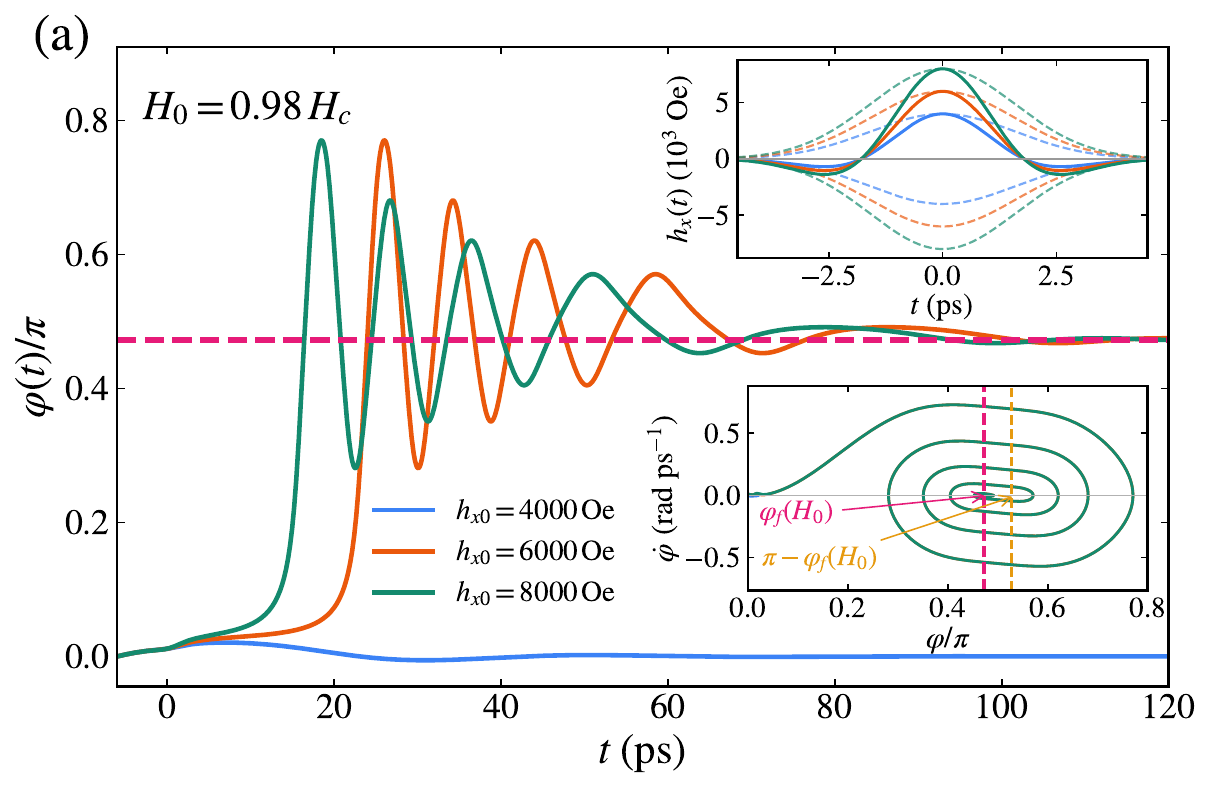}%
\includegraphics[width=0.43\linewidth]{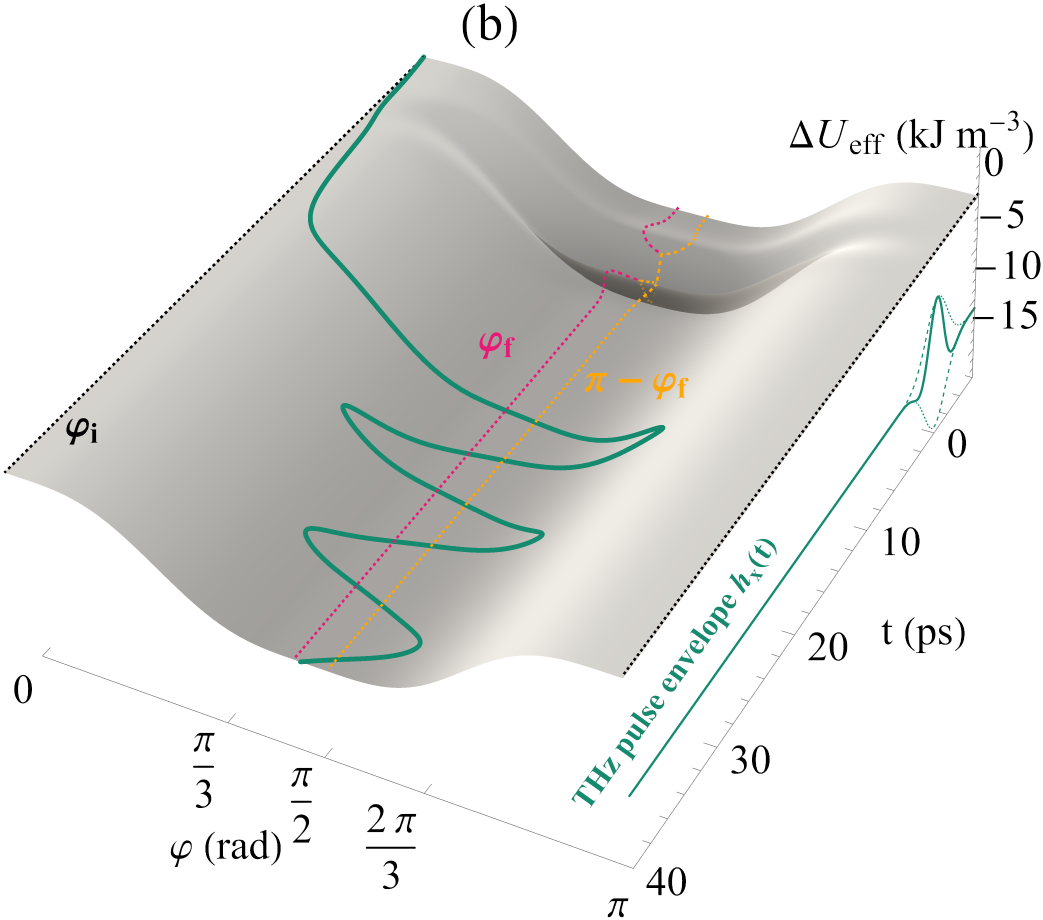}
\caption{\justifying{Longitudinal-pulse dynamics for
$H_x(t)=H_0+h_x(t)$, $H_y=0$, with $H_0=0.98H_c$,
$\omega_d/(2\pi)=0.140$~THz, and $\tau=2.25$~ps.
(a) Time dependence of $\varphi/\pi$ for
$h_{x0}=4.0\times10^3$,
$6.0\times10^3$, and $8.0\times10^3$~Oe.
The upper inset shows the pulse
waveforms (solid) and Gaussian envelopes (dashed). The lower
inset shows phase-space trajectories
$(\varphi/\pi,\dot\varphi)$. Dashed guides indicate the
two neighboring field-stabilized equilibrium directions.
(b) Time-dependent effective-potential surface
$U_{\mathrm{eff}}(\pi/2,\varphi,t)$ under longitudinal
excitation, for $h_{x0}=8.0\times10^3$~Oe,
with the in-plane trajectory shown in green. The surface illustrates the transient change
in the potential during the pulse and the subsequent motion
toward a neighboring minimum.
Its energy axis is in $10^4$~erg\,cm$^{-3}$.
Initial conditions at $t=-6$~ps are
$\dot\varphi=0.01$~rad\,ps$^{-1}$ with
$\varphi=\vartheta_1=\dot\vartheta_1=0$.}}
\label{fig:figure3}
\end{figure*}

\subsection{Slowly increasing longitudinal field}
\label{sec:linear_ramp}

We first consider a slowly varying longitudinal magnetic field that
increases linearly in time,
\begin{equation}
H_x(t)=H_0(1+\eta t),\qquad H_y=0,
\label{eq:linear_ramp}
\end{equation}
starting from $H_0=0.98H_c$ at three different ramp rates,
$\eta=(0.75,\,1.00,\,2.00)\times10^9~\mathrm{s}^{-1}$.
As $H_x(t)$ grows, the potential barrier $\Delta U_b$ around
$\varphi=0$ shrinks and the neighboring minimum $\varphi_f$
shifts toward $\pi/2$, see Figs.~\ref{fig:figure2}(a) and~\ref{fig:figure2}(c).
The aligned state loses static stability at
\begin{equation}
t_c=\frac{H_c/H_0-1}{\eta},
\end{equation}
when $H_x(t_c)=H_c$ and the potential curvature
$\partial^2 U_{\mathrm{eff}}/\partial\varphi^2|_{\varphi=0}$
vanishes, forming a locally flat plateau around $\varphi=0$.
For the three ramp rates considered, the corresponding critical times
are $t_c=27.2$, $20.4$, and $10.2$~ps, respectively.

In a purely longitudinal geometry ($H_y=0$), the aligned state
$\varphi=0$ experiences zero torque and remains an exact stationary
solution of Eqs.~\eqref{eq:smallphi} and~\eqref{eq:smalltheta}
even for $t>t_c$. To seed the departure from this state, we introduce
a small initial angular velocity
$\dot\varphi(0)=10^{-2}~\mathrm{rad\,ps^{-1}}$,
identical for all three ramp rates.

The resulting trajectories exhibit the same sequence of dynamical
stages (Fig.~\ref{fig:linear_ramp}). Up to the loss of static stability,
the N\'eel vector remains within a few degrees of its initial
orientation. Immediately past $t_c$, critical slowing down near the
flat potential maximum delays the onset of large-angle rotation.
Once the N\'eel vector enters the steep part of the potential
landscape, it rapidly rotates toward $\varphi=\pi/2$, overshoots
the minimum, and subsequently undergoes damped oscillations
governed by $\Gamma$ before settling near $\varphi=\pi/2$.
Increasing the ramp rate advances the loss of static stability
and reduces the subsequent dynamical delay, while the final
reorientation remains approximately $90^\circ$.
For all three trajectories, the out-of-plane deviation remains
within $|\vartheta_1|<1^\circ$, confirming that the rotation
is confined close to the $(111)$ plane.

\subsection{Longitudinal terahertz pulse: spin-flop reorientation}
\label{spin_flop}

While a linear ramp switches the N\'eel vector by permanently removing the
barrier above $H_c$, practical ultrafast control requires holding the
system in a metastable state below $H_c$ and triggering reorientation
with a short pulse.
Retaining a static subcritical bias $0<H_0<H_c$
preserves two distinct field-stabilized minima ($\varphi=0$ and
$\varphi_f$), enabling persistent reorientation under the applied static bias.
We first apply a finite longitudinal terahertz pulse along $x$:
\begin{equation}
H_x(t)=H_0+h_x(t),\qquad H_y(t)=0,
\label{eq:longfield}
\end{equation}
with the Gaussian-enveloped waveform
\begin{equation}
h_x(t)=h_{x0}\exp(-t^2/\tau^2)\cos(\omega_d t),
\label{eq:longpulse}
\end{equation}
where $h_{x0}$ is the signed pulse amplitude, $\tau$ is the pulse duration
parameter, and $\omega_d$ is the carrier angular frequency. Rather than
exerting a direct torque, $h_x(t)$ dynamically modulates the curvature of
the potential well at $\varphi=0$. During positive half-cycles where
$H_x(t)>H_c$, the local barrier vanishes transiently [Eq.~\eqref{eq:scales}
and Fig.~\ref{fig:figure2}(a)], opening an escape path out of the initial
well before the pulse subsides.

Because $H_y=0$ preserves reflection symmetry, $\varphi=0$ remains an
exact stationary solution of Eqs.~\eqref{eq:smallphi} and~\eqref{eq:smalltheta},
so deterministic switching still requires a finite seed perturbation. In
Fig.~\ref{fig:figure3}, we set $H_0=0.98H_c$, tune the carrier frequency
to the zero-field in-plane resonance $\omega_d/(2\pi)=0.140$~THz, take
$\tau=2.25$~ps, and initialize the trajectory at $t=-6$~ps with
$\varphi=\vartheta_1=\dot\vartheta_1=0$ and $\dot\varphi=0.01$~rad\,ps$^{-1}$.
Figure~\ref{fig:figure3}(a) compares three pulse amplitudes:
$h_{x0}=4.0\times10^3$, $6.0\times10^3$, and $8.0\times10^3$~Oe. At
$h_{x0}=4.0\times10^3$~Oe, the barrier is suppressed too briefly for the
seeded trajectory to escape, so the N\'eel vector remains in the initial
basin and relaxes back to $\varphi=0$. At $h_{x0}=6.0\times10^3$ and
$8.0\times10^3$~Oe, the trajectory crosses the transient saddle,
overshoots the neighboring well, and relaxes into the field-biased
minimum at $\varphi_f\simeq 85^\circ$ [shifted from the zero-field $60^\circ$
easy axis by $H_0=0.98H_c$; see Eq.~\eqref{eq:biasangles} and
Fig.~\ref{fig:figure2}(c)]. The phase portraits in the lower inset of
Fig.~\ref{fig:figure3}(a) separate sub-threshold relaxation around
$\varphi=0$ from post-barrier capture around $\varphi_f$. Figure~\ref{fig:figure3}(b)
shows the trajectory for $h_{x0}=8.0\times10^3$~Oe on the time-dependent
potential surface $U_{\mathrm{eff}}(\pi/2,\varphi,t)$, illustrating how
transient flattening of the barrier transfers the system into the adjacent
minimum.

\subsection{Transverse terahertz pulse: torque-driven reorientation}
\label{hy_section}

\begin{figure*}[t]
\centering
\includegraphics[width=0.97\linewidth]{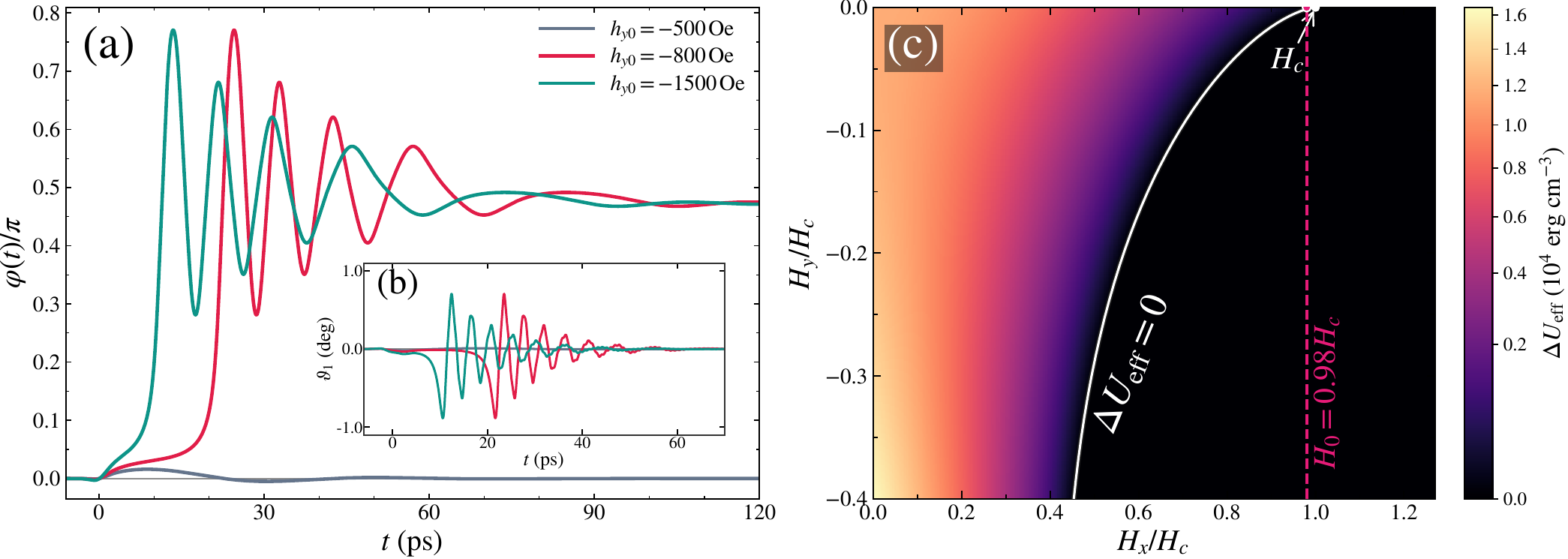}
\caption{\justifying{
Terahertz-driven N\'eel-vector reorientation and static energy-barrier landscape in NiO under transverse magnetic excitation.
(a) Time evolution of the normalized in-plane angle $\varphi(t)/\pi$ for a constant longitudinal bias $H_x=H_0=0.98H_c$ and transverse pulses $H_y(t)=h_{y0}\cos(\omega_d t)e^{-t^2/\tau^2}$, with $\omega_d/(2\pi)=0.140$~THz, $\tau=2.25$~ps, and amplitudes $h_{y0}=-5.0\times10^2$, $-8.0\times10^2$, and $-1.5\times10^3$~Oe.
(b) Corresponding out-of-plane deviations $\vartheta_1(t)=\vartheta(t)-\pi/2$.
(c) Static energy barrier $\Delta U_{\mathrm{eff}}$ as a function of the normalized longitudinal and transverse fields, $H_x/H_c$ and $H_y/H_c$, calculated from the in-plane effective potential.
The barrier is defined as the smaller of the two saddle-point energy differences relative to the metastable minimum connected to the initial state $\varphi=0$.
The white curve marks the loss of the metastable minimum, where $\Delta U_{\mathrm{eff}}=0$.
The magenta dashed line indicates the longitudinal bias $H_0=0.98H_c$ used in (a) and (b), while the white arrow identifies the local-instability field $H_c$ at $H_y=0$. Panel (c) shows static fields, whereas the transverse pulse traces a time-dependent path along the marked bias line.
}}
\label{fig:figure4}
\end{figure*}

In the longitudinal geometry, switching relies purely on parametric
curvature modulation and therefore demands both an initial velocity
perturbation and relatively strong terahertz fields
($h_{x0}\ge 6.0\times10^3$~Oe). Both limitations are removed by keeping
the longitudinal bias $H_0$ fixed and directing the terahertz pulse
perpendicular to it along $y$:
\begin{equation}
H_x(t)=H_0,\qquad H_y(t)=h_y(t),
\label{eq:transfield}
\end{equation}
where $0<H_0<H_c$ and
\begin{equation}
h_y(t)=h_{y0}\exp(-t^2/\tau^2)\cos(\omega_d t),
\label{eq:transpulse}
\end{equation}
with the same parameters $H_0=0.98H_c$, $\omega_d/(2\pi)=0.140$~THz, and
$\tau=2.25$~ps as in Sec.~\ref{spin_flop}. A nonzero transverse field
$H_y$ breaks the $\varphi\leftrightarrow-\varphi$ reflection symmetry of
the in-plane potential [Fig.~\ref{fig:figure2}(b)] and introduces the
cross-term $+\chi_\perp H_0 h_y\sin\varphi\cos\varphi$ in Eq.~\eqref{eq:ueff}.
Evaluating Eq.~\eqref{eq:smallphi} at $\varphi=0$ for an initially
stationary N\'eel vector ($\varphi=\vartheta_1=\dot\varphi=\dot\vartheta_1=0$
at $t=-6$~ps) gives
\begin{equation}
\ddot\varphi=-\gamma^2 H_0 h_y(t).
\end{equation}
Thus, unlike longitudinal driving, a transverse pulse exerts a direct
in-plane torque from exact rest: for $H_0>0$, a negative half-cycle
$h_y<0$ immediately accelerates $\varphi$ toward positive angles without
any seed perturbation. Simultaneously, the time-dependent transverse field and the in-plane rotation excite out-of-plane oscillations $\vartheta_1(t)$ through the terms $\gamma\dot h_y(t)\cos\varphi$ and $-2\gamma A\dot\varphi$ in Eq.~\eqref{eq:smalltheta}, respectively. These oscillations, in turn, affect the in-plane rotation through the term $-2\gamma A\dot\vartheta_1$ in Eq.~\eqref{eq:smallphi}.

Figure~\ref{fig:figure4}(a) demonstrates that transverse excitation reduces
the required terahertz field amplitude by nearly an order of magnitude
compared with longitudinal excitation. While a weak pulse
$h_{y0}=-5.0\times10^2$~Oe produces only a small transient excursion that
returns to $\varphi=0$, pulses with $h_{y0}=-8.0\times10^2$ and
$-1.5\times10^3$~Oe switch the N\'eel vector directly from rest into the
neighboring minimum at $\varphi_f\simeq 85^\circ$. As shown in
Fig.~\ref{fig:figure4}(b), the accompanying out-of-plane excursion
$\vartheta_1(t)$ remains below $0.89^\circ$ ($0.0155$~rad) throughout the
switching event, confirming the validity of the easy-plane expansion.

The efficiency of transverse excitation near $H_c$ is explained by the
static escape-barrier map in Fig.~\ref{fig:figure4}(c), which plots the
smaller saddle-point barrier $\Delta U_{\mathrm{eff}}$ from the well
connected to $\varphi=0$ as a function of $H_x/H_c$ and $H_y/H_c$. The
solid white curve marks the local-instability boundary $\Delta U_{\mathrm{eff}}=0$
where the metastable minimum disappears; along $H_y=0$, this boundary
terminates at the local-instability point $H_x=H_c$ (white arrow). As
$|H_y|/H_c$ increases, the longitudinal field needed to eliminate the
barrier decreases rapidly, bending the $\Delta U_{\mathrm{eff}}=0$ curve
toward smaller $H_x/H_c$. During a transverse pulse at fixed bias
$H_0=0.98H_c$, the instantaneous field moves vertically along the magenta
dashed line in Fig.~\ref{fig:figure4}(c). Because this line lies close to
the cusp at $(1,0)$, even a small transverse excursion ($|H_y|/H_c\approx 0.017$
for $h_{y0}=-8.0\times10^2$~Oe) crosses the white $\Delta U_{\mathrm{eff}}=0$
curve into the barrierless region. At the same time, Fig.~\ref{fig:figure4}(c)
reflects static fields, whereas the terahertz field oscillates on a
picosecond timescale. For $h_{y0}=-5.0\times10^2$~Oe
($|H_y|/H_c\approx 0.011$), the instantaneous field briefly crosses the
static $\Delta U_{\mathrm{eff}}=0$ curve, but $h_y(t)$ reverses sign before
the N\'eel vector gains sufficient momentum to clear the restored barrier.
Above the dynamic threshold ($|h_{y0}|\gtrsim 8.0\times 10^2$~Oe), the
combined torque and barrier suppression carry the trajectory past the
saddle before the initial well recovers.

\section{Discussion and conclusion}
\label{sec:discussion_conclusion}

Nonlinear N\'eel-vector reorientation in single-domain AFM-II NiO has been
analyzed by eliminating the small sublattice canting from the two-sublattice
equations in the strong-exchange, low-frequency limit. The resulting equations of motion describe fully nonlinear in-plane rotations $\varphi$ while accounting for their field-induced coupling to small out-of-plane deviations $\vartheta_1$. Comparison of the three field protocols distinguishes quasi-static loss of
stability from longitudinally and transversely driven dynamical switching.
In the slow longitudinal ramp, exceeding the local-instability field $H_c$
flattens the potential around $\varphi=0$ into an unstable plateau so that
a small perturbation leads to instability growth, rapid rotation, and
relaxation toward $\varphi=\pi/2$ net reorientation.
By contrast, under a static subcritical bias $H_0=0.98H_c$ where the
aligned state remains a metastable local minimum, a finite
longitudinal terahertz pulse transiently suppresses the barrier and
transfers a seeded trajectory into the neighboring field-stabilized
minimum at $\varphi_f\simeq 85^\circ$. Applying the terahertz pulse
transversely to $H_0$ breaks $\varphi\leftrightarrow-\varphi$ reflection
symmetry, exerts a direct torque from rest, and lowers the threshold
terahertz field by nearly an order of magnitude, while keeping
out-of-plane excursions below $1^\circ$.

Beyond deterministic switching between metastable states, these results
demonstrate how a longitudinal field near $H_c$ softens the effective
curvature of the in-plane potential while preserving exchange-enhanced
high-frequency spin dynamics. Consequently, periodic longitudinal field
modulation around a subcritical bias $H_0\lesssim H_c$ strongly modulates
the restoring force of the soft in-plane magnon mode. Exploring whether
this parametric curvature modulation enables parametric amplification of
terahertz spin waves and weak terahertz signals is a direct direction for
further theoretical and experimental study. Finally, while these predictions
establish intrinsic single-domain thresholds within a two-sublattice
description, quantitative switching fields in macroscopic or multidomain
NiO crystals will also depend on domain-wall pinning, magnetoelastic
couplings, and multi-sublattice interactions~\cite{wang2018}.

\putbib
\end{bibunit}


\clearpage

\begin{bibunit}
 \onecolumngrid                                                                                     

\setcounter{section}{0}
\setcounter{equation}{0}
\setcounter{figure}{0}
\renewcommand\thesection{S.\arabic{section}}
\renewcommand\theequation{S.\arabic{equation}}
\renewcommand\thefigure{S.\arabic{figure}}
\section*{Supplementary}\label{appendix1}

\section{Symmetry of the AFM-II magnetic unit cell and ordered state of NiO}
\label{app:nio_symmetry}

The symmetry analysis is carried out for a single magnetic twin ($T$) domain
of NiO. Above $T_{\mathrm N}$, the paramagnetic crystal belongs to the cubic
space group $Fm\bar3m$ (No.~225). Below $T_{\mathrm N}$, type-II
antiferromagnetic (AFM-II) order develops with one of the four equivalent
propagation vectors at the $L$ point of the face-centered-cubic Brillouin zone;
fixing $\bm k_L=(\frac12,\frac12,\frac12)$ selects a single $T$ domain whose
trigonal axis is parallel to $[111]$~\cite{shull1951,roth1960,pomjakushin2024}.
For this wave vector, the point-group symmetry that leaves $\bm k_L$ invariant
up to a reciprocal-lattice vector (the little co-group) is reduced from $O_h$
to $D_{3d}$. We adopt the orthonormal coordinate frame introduced in the main
text,
\begin{equation}
\bm e_x=\frac{[11\bar2]}{\sqrt6},\qquad
\bm e_y=\frac{[\bar110]}{\sqrt2},\qquad
\bm e_z=\frac{[111]}{\sqrt3}.
\label{eq:nio_sym_axes}
\end{equation}

In addition to point-group operations, magnetic invariants must respect
translational symmetry. The primitive lattice translation
$\bm\tau=(0,\frac12,\frac12)$ (denoted as the operator $t_{\bm\tau}$ below)
exchanges adjacent ferromagnetic $(111)$ planes belonging to opposite magnetic
sublattices. Consequently, the staggered N\'eel vector $\bm l$ at $\bm k_L$ is
odd under $t_{\bm\tau}$, whereas homogeneous ($\bm k=0$, $\Gamma$-point)
quantities---the net magnetization $\bm m$ and external electromagnetic fields
$\bm H$ and $\bm E$---are even under $t_{\bm\tau}$~\cite{turov2001,pomjakushin2024}.

For the $\mathrm{Ni}^{2+}$ ions occupying the $4a$ Wyckoff positions, the
staggered order parameter $\bm l$ decomposes into two irreducible
representations (irreps) of the $L$-point little co-group
$D_{3d}$~\cite{pomjakushin2024}: the one-dimensional representation $mL_2^+$
(point-group symmetry $A_{2g}$), corresponding to the out-of-plane component
$l_z\parallel[111]$, and the two-dimensional representation $mL_3^+$
(point-group symmetry $E_g$), spanning the in-plane components $(l_x,l_y)$
within the $(111)$ plane. Table~\ref{tab:nio_little_group} lists the character
table of $D_{3d}$ together with the transformation classification of both the
staggered N\'eel-vector components and the homogeneous axial and polar vectors.
Because the spatial inversion center $i$ coincides with a $\mathrm{Ni}^{2+}$
site, inversion maps each magnetic sublattice onto itself; hence both $\bm m$
and $\bm l$ transform as inversion-even ($g$) axial vectors, in contrast to
antiferromagnet such as $\mathrm{Cr}_2\mathrm{O}_3$
where inversion exchanges opposite-spin
sublattices~\cite{dubrovin2026cr,zvezdin2020febo3}.

\begin{table}[H]
\caption{Character table and irreducible representations of the $L$-point
little co-group $D_{3d}$ in the axes of Eq.~\eqref{eq:nio_sym_axes}
(alternative Bethe notation $\Gamma_j^{\pm}$ is given in parentheses).
The $L$-point magnetic irrep labels $mL_2^+$ and $mL_3^+$~\cite{pomjakushin2024}
apply exclusively to the staggered coordinates $l_i$, whereas $m_i, H_i$ and
$E_i, P_i$ are homogeneous ($\bm k=0$) axial and polar vectors, respectively.}
\label{tab:nio_little_group}
\centering\footnotesize
\renewcommand{\arraystretch}{1.25}
\setlength{\tabcolsep}{5pt}
\begin{tabular}{c|rrrrrr|l}
\hline\hline
$D_{3d}$ irrep & $E$ & $2C_3$ & $3C_2'$ & $i$ & $2S_6$ & $3\sigma_d$ & Representative basis functions \\
\hline
$A_{1g}$ ($\Gamma_1^+$) & 1&1&1&1&1&1 & $1,\ l_x^2+l_y^2,\ l_z^2$ \\
$A_{2g}$ ($\Gamma_2^+$) & 1&1&$-1$&1&1&$-1$ & $m_z,\ H_z,\ l_z\ (mL_2^+)$ \\
$E_g$ ($\Gamma_3^+$) & 2&$-1$&0&2&$-1$&0 & $(m_x,m_y),\ (H_x,H_y),\ (l_x,l_y)\ (mL_3^+)$ \\
$A_{1u}$ ($\Gamma_1^-$) & 1&1&1&$-1$&$-1$&$-1$ & $m_z P_z$ \\
$A_{2u}$ ($\Gamma_2^-$) & 1&1&$-1$&$-1$&$-1$&1 & $E_z,\ P_z$ \\
$E_u$ ($\Gamma_3^-$) & 2&$-1$&0&$-2$&1&0 & $(E_x,E_y),\ (P_x,P_y)$ \\
\hline\hline
\end{tabular}
\end{table}

Although $(l_x,l_y)$ and $(m_x,m_y)$ belong to the same point-group irrep
$E_g$ (and $l_z, m_z$ both belong to $A_{2g}$), they cannot be mixed linearly
in the energy density because of their opposite parities under $t_{\bm\tau}$.
Table~\ref{tab:nio_exchange_generators} summarizes the action of the $D_{3d}$
generators---inversion $i$, the threefold rotation $3_z$ by $2\pi/3$ around
$\bm e_z$, and the twofold rotation $2_y$ by $\pi$ around $\bm e_y$---together
with the sublattice-exchanging translation $t_{\bm\tau}$.

\begin{table}[H]
\caption{Transformation of homogeneous and staggered fields under the
generators of $D_{3d}$ and the sublattice-exchanging translation $t_{\bm\tau}$.
Here $R_3$ denotes a rotation by $2\pi/3$ in the $(x,y)$ plane and
$D_y=\mathrm{diag}(-1,1,-1)$.}
\label{tab:nio_exchange_generators}
\centering\footnotesize
\renewcommand{\arraystretch}{1.22}
\setlength{\tabcolsep}{8pt}
\begin{tabular}{c|cccc}
\hline\hline
Quantity & $i$ & $3_z$ & $2_y$ & $t_{\bm\tau}$ \\
\hline
$\bm m$ (net magnetization) & $+\bm m$ & $R_3\bm m$ & $D_y\bm m$ & $+\bm m$ \\
$\bm l$ (N\'eel vector) & $+\bm l$ & $R_3\bm l$ & $D_y\bm l$ & $-\bm l$ \\
$\bm H$ (magnetic field) & $+\bm H$ & $R_3\bm H$ & $D_y\bm H$ & $+\bm H$ \\
$\bm E,\bm P$ (polar vectors) & $-\bm E,-\bm P$ & $R_3(\bm E,\bm P)$ & $D_y(\bm E,\bm P)$ & $+(\bm E,\bm P)$ \\
\hline\hline
\end{tabular}
\end{table}

Two general selection rules follow immediately from
Table~\ref{tab:nio_exchange_generators}:
(i) invariance under $t_{\bm\tau}$ requires every term in the macroscopic
energy density to contain an even number of staggered order parameters $\bm l$,
forbidding linear-in-$\bm l$ invariants such as $\bm m\cdot\bm l$ or
$\bm H\cdot\bm l$; and
(ii) invariance under both $i$ and $t_{\bm\tau}$ forbids any bulk linear
magnetoelectric coupling (terms bilinear in $\bm E$ and $\bm l$, or $\bm E$ and
$\bm m$), because $\bm E$ is inversion-odd whereas both $\bm l$ and $\bm m$
are inversion-even. Thus, electric fields do not enter the leading-order bulk
magnetic energy of ideal AFM-II NiO.

\begin{table}[H]
\caption{Selected quadratic and higher-order basis functions of $\bm l$ and
$\bm H$ classified by the irreps of $D_{3d}$. All combinations are even under
$t_{\bm\tau}$ (zero net wave vector). Only combinations transforming as the
identity representation $A_{1g}$ enter the scalar energy density.}
\label{tab:nio_invariants}
\centering\footnotesize
\renewcommand{\arraystretch}{1.22}
\setlength{\tabcolsep}{7pt}
\begin{tabular}{c|l|l}
\hline\hline
Irrep & Basis functions & Role in the reduced model \\
\hline
$A_{1g}$ & $l_x^2+l_y^2,\ l_z^2$ & Easy-plane anisotropy $K_{\mathrm{out}}l_z^2$ \\
$E_g$ & $(l_x^2-l_y^2,\ 2l_xl_y)$ & Non-scalar quadratic harmonics \\
$E_g$ & $(l_zl_x,\ l_zl_y)$ & Non-scalar mixed harmonics \\
$A_{1g}$ & $\operatorname{Re}(l_x+i l_y)^6$ & Leading sixfold in-plane anisotropy \\
$A_{1g}$ & $H^2-(\bm H\cdot\bm l)^2$ & Exchange-induced magnetic contribution \\
\hline\hline
\end{tabular}
\end{table}

Constructing scalar invariants ($A_{1g}$ and even under $t_{\bm\tau}$) from
the basis functions in Table~\ref{tab:nio_invariants} yields the magnetic
anisotropy energy density~\cite{turov2001,zvezdin2020febo3}. At second order
in $\bm l$, only $l_x^2+l_y^2$ and $l_z^2$ transform as $A_{1g}$, whereas
$(l_x^2-l_y^2,2l_xl_y)$ and $(l_zl_x,l_zl_y)$ transform as $E_g$ and cannot
appear individually. Using $|\bm l|^2=l_x^2+l_y^2+l_z^2\simeq1$, the two
quadratic $A_{1g}$ terms reduce, up to an additive constant, to the easy-plane
anisotropy $K_{\mathrm{out}}l_z^2=K_{\mathrm{out}}\cos^2\vartheta$
($K_{\mathrm{out}}>0$). Because $l_x^2+l_y^2=\sin^2\vartheta$ is isotropic
within the $(111)$ plane, the lowest-order $A_{1g}$ invariant that breaks
continuous rotational symmetry at $\vartheta=\pi/2$ is sixth order in the
in-plane components, $\operatorname{Re}(l_x+i l_y)^6=\sin^6\vartheta\cos6\varphi$.
Combining both terms yields Eq.~\eqref{eq:anis} of the main text:
\begin{align}
U_A&=K_{\mathrm{out}}l_z^2
-K_{\mathrm{in}}\operatorname{Re}(l_x+i l_y)^6\nonumber\\
&=K_{\mathrm{out}}\cos^2\vartheta
-K_{\mathrm{in}}\sin^6\vartheta\cos6\varphi.
\label{eq:nio_sym_anisotropy}
\end{align}
Similarly, pairing $\bm H$ with $\bm m$ and $\bm l$ produces the Zeeman
coupling $-2m_0\bm m\cdot\bm H$ and the quadratic exchange-induced
$A_{1g}$ invariant $H^2-(\bm H\cdot\bm l)^2$, which arises explicitly upon
eliminating the sublattice canting in Sec.~\ref{app:derivation}.

In equilibrium at $\bm H=0$, selecting one of the six degenerate minima of
Eq.~\eqref{eq:nio_sym_anisotropy}---namely the spin ($S$) domain with
$\bm l_0=\bm e_x$ ($\varphi=0$)---lowers the crystal symmetry to the
monoclinic magnetic space group $C_c2/c$~\cite{pomjakushin2024}. While
$C_c2/c$ permits a small static out-of-plane tilt via the fourth-order
invariant $l_z(l_x^3-3l_xl_y^2)$, our ideal easy-plane model neglects this
secondary canting and sets $\vartheta=\pi/2$ at $\bm H=0$.

\section{Derivation from the two-sublattice equations}
\label{app:derivation}

\subsection{Two-sublattice Lagrangian and elimination of canting}

We derive the effective equations of motion used in Sec.~\ref{sec:results}
from a two-sublattice description with unit magnetization vectors $\bm m_A$
and $\bm m_B$, related to $\bm m$ and $\bm l$ by Eq.~\eqref{eq:order}. The
polar and azimuthal angles of the two sublattices are parameterized as
\begin{equation}
\vartheta_A=\vartheta-\epsilon,\quad
\vartheta_B=\pi-\vartheta-\epsilon,\qquad
\varphi_A=\varphi+\beta,\quad
\varphi_B=\pi+\varphi-\beta,
\label{eq:angles}
\end{equation}
where $\epsilon$ and $\beta$ denote the polar and azimuthal canting angles,
assumed small ($|\epsilon|,|\beta|\ll1$), whereas the in-plane N\'eel-vector
angle $\varphi$ is unrestricted. Expanding $\bm m=(\bm m_A+\bm m_B)/2$ and
$\bm l=(\bm m_A-\bm m_B)/2$ to first order in $\epsilon$ and $\beta$ gives
\begin{equation}
\begin{aligned}
m_x&=-\epsilon\cos\vartheta\cos\varphi-\beta\sin\vartheta\sin\varphi,\qquad
m_y=-\epsilon\cos\vartheta\sin\varphi+\beta\sin\vartheta\cos\varphi,\\
m_z&=\epsilon\sin\vartheta,\qquad
\bm l=(\sin\vartheta\cos\varphi,\sin\vartheta\sin\varphi,\cos\vartheta)+O(\epsilon^2,\beta^2),
\end{aligned}
\label{eq:appvectors}
\end{equation}
which satisfy $\bm m\cdot\bm l=0$ and $m^2=\epsilon^2+\beta^2\sin^2\vartheta$
at leading order.

The starting two-sublattice Lagrangian density and Gilbert Rayleigh
dissipation function per unit volume are
\begin{equation}
\mathcal L=\mathcal L_{\mathrm B}-U_{\mathrm{Ex}}-U_A-U_Z,
\qquad
\mathcal R_{\mathrm G}=\frac{\alpha m_0}{2\gamma}
\bigl(|\dot{\bm m}_A|^2+|\dot{\bm m}_B|^2\bigr),
\label{eq:lagdef}
\end{equation}
where $m_0$ is the sublattice saturation magnetization, $\mathcal L_{\mathrm B}$
is the spin Berry-phase term, and $U_{\mathrm{Ex}}$, $U_A$, and $U_Z$ are
the exchange, anisotropy, and Zeeman energy densities. Substituting
Eq.~\eqref{eq:angles} into the standard two-sublattice Berry term
$\mathcal L_{\mathrm B}=-(m_0/\gamma)(\cos\vartheta_A\dot\varphi_A+\cos\vartheta_B\dot\varphi_B)$,
expanding to first order in $\epsilon$ and $\beta$, and discarding the total
time derivative $-(2m_0/\gamma)\,d(\beta\cos\vartheta)/dt$ yields
\begin{equation}
\mathcal L_{\mathrm B}=-\frac{2m_0}{\gamma}\sin\vartheta
(\epsilon\dot\varphi+\beta\dot\vartheta).
\label{eq:berry}
\end{equation}
Using $\bm m_A\cdot\bm m_B=2m^2-1$ and
$U_Z=-m_0(\bm m_A+\bm m_B)\cdot\bm H=-2m_0\bm m\cdot\bm H$ for an in-plane
field $\bm H=(H_x,H_y,0)$, the exchange and Zeeman energy densities become
\begin{equation}
U_{\mathrm{Ex}}=2\lambda_{\mathrm{Ex}}m_0^2
(\epsilon^2+\beta^2\sin^2\vartheta),\qquad
U_Z=2m_0(\epsilon\cos\vartheta\,A+\beta\sin\vartheta\,B),
\label{eq:appexzeeman}
\end{equation}
where $\lambda_{\mathrm{Ex}}>0$ is the homogeneous exchange constant, and
$A=H_x\cos\varphi+H_y\sin\varphi$ and $B=H_x\sin\varphi-H_y\cos\varphi$ are
the in-plane field projections. The anisotropy density $U_A$ is given by
Eq.~\eqref{eq:anis} and derived from symmetry in Sec.~\ref{app:nio_symmetry}.

Dissipative dynamics is governed by the Euler--Lagrange equations
\begin{equation}
\frac{d}{dt}\frac{\partial\mathcal L}{\partial\dot q}
-\frac{\partial\mathcal L}{\partial q}
+\frac{\partial\mathcal R_{\mathrm G}}{\partial\dot q}=0,
\label{eq:el}
\end{equation}
for each generalized coordinate $q\in\{\epsilon,\beta,\varphi,\vartheta\}$.
In the strong-exchange, low-frequency regime, the characteristic dynamical
frequencies and $\gamma|\bm H|$ are much smaller than the exchange frequency
\begin{equation}
\omega_{\mathrm{Ex}}=2\gamma\lambda_{\mathrm{Ex}}m_0.
\label{eq:omegaex}
\end{equation}
Because $\mathcal L$ contains no time derivatives of $\epsilon$ or $\beta$
and $\partial\mathcal R_{\mathrm G}/\partial\dot\epsilon$,
$\partial\mathcal R_{\mathrm G}/\partial\dot\beta$ are negligible at leading
exchange order, the canting variables follow $\bm l(t)$ and $\bm H(t)$
adiabatically:
\begin{equation}
\begin{aligned}
4\lambda_{\mathrm{Ex}}m_0^2\epsilon
&=-\frac{2m_0}{\gamma}\sin\vartheta\dot\varphi
-2m_0\cos\vartheta\,A,\\
4\lambda_{\mathrm{Ex}}m_0^2\beta\sin^2\vartheta
&=-\frac{2m_0}{\gamma}\sin\vartheta\dot\vartheta
-2m_0\sin\vartheta\,B,
\end{aligned}
\label{eq:appcantingEL}
\end{equation}
which solve algebraically to
\begin{align}
\epsilon&=-\frac{\sin\vartheta\dot\varphi
+\gamma\cos\vartheta\,A}{\omega_{\mathrm{Ex}}},
\label{eq:eps}\\
\beta&=-\frac{\dot\vartheta+\gamma B}
{\omega_{\mathrm{Ex}}\sin\vartheta}.
\label{eq:beta}
\end{align}
These expressions hold away from the polar coordinate singularity
$\sin\vartheta=0$, which is never approached near the $(111)$ easy plane. For
the terahertz-pulse trajectories computed in the main text, reconstructing
the canting from Eqs.~\eqref{eq:eps} and~\eqref{eq:beta} yields
$|\epsilon|<4.0\times10^{-3}$ and $|\beta|<6.3\times10^{-3}$, confirming
\emph{a posteriori} that the small-canting approximation holds accurately
throughout the switching dynamics.

Introducing the static transverse susceptibility
\begin{equation}
\chi_\perp=\frac{2\gamma m_0}{\omega_{\mathrm{Ex}}}
=\frac{1}{\lambda_{\mathrm{Ex}}},
\label{eq:chi}
\end{equation}
and substituting Eqs.~\eqref{eq:eps} and~\eqref{eq:beta} back into
Eq.~\eqref{eq:lagdef} eliminates $\epsilon$ and $\beta$ and yields the
effective N\'eel-vector Lagrangian density [Eq.~\eqref{eq:leff}],
\begin{equation}
\mathcal L_{\mathrm{eff}}=
\frac{\chi_\perp}{2\gamma^2}
\left[(\sin\vartheta\dot\varphi+\gamma\cos\vartheta\,A)^2
+(\dot\vartheta+\gamma B)^2\right]-U_A.
\label{eq:appcomplete}
\end{equation}
Using the trigonometric identity
$\cos^2\vartheta\,A^2+B^2=H^2-(\bm H\cdot\bm l)^2$, the static potential
part of Eq.~\eqref{eq:appcomplete} reproduces Eq.~\eqref{eq:ueff}. Similarly,
retaining leading-order terms in $|\dot{\bm m}_A|^2+|\dot{\bm m}_B|^2$ reduces
the sublattice Gilbert functional to Eq.~\eqref{eq:reff},
\begin{equation}
\mathcal R_{\mathrm G}
=\frac{\alpha m_0}{\gamma}
(\dot\vartheta^2+\sin^2\vartheta\dot\varphi^2)
=\frac{\chi_\perp\Gamma}{2\gamma^2}
(\dot\vartheta^2+\sin^2\vartheta\dot\varphi^2),
\label{eq:appgilbert}
\end{equation}
where $\Gamma=\alpha\omega_{\mathrm{Ex}}$ is the exchange-enhanced damping
rate. Even for $\alpha\ll1$, multiplication by $\omega_{\mathrm{Ex}}$ produces
a sizable relaxation rate $\Gamma$; here $\alpha$ is treated as a
phenomenological damping parameter fitted to the NiO resonance linewidth
rather than assigned to a single microscopic relaxation
mechanism~\cite{moriyama2019,moriyama2020}.

\subsection{Angular equations and the easy-plane expansion}

Along an evolving trajectory, the total time derivatives of the field
projections $A$ and $B$ contain both explicit field derivatives and angular
rotation terms:
\begin{equation}
\dot A=\dot H_x\cos\varphi+\dot H_y\sin\varphi-B\dot\varphi,
\qquad
\dot B=\dot H_x\sin\varphi-\dot H_y\cos\varphi+A\dot\varphi.
\label{eq:appABderivative}
\end{equation}
The canonical momenta conjugate to $\varphi$ and $\vartheta$ follow from
Eq.~\eqref{eq:appcomplete} as
\begin{equation}
\frac{\partial\mathcal L_{\mathrm{eff}}}{\partial\dot\varphi}
=\frac{\chi_\perp}{\gamma^2}\sin\vartheta
(\sin\vartheta\dot\varphi+\gamma\cos\vartheta\,A),\qquad
\frac{\partial\mathcal L_{\mathrm{eff}}}{\partial\dot\vartheta}
=\frac{\chi_\perp}{\gamma^2}(\dot\vartheta+\gamma B).
\label{eq:appmomenta}
\end{equation}
Applying Eq.~\eqref{eq:el} to $\mathcal L_{\mathrm{eff}}$ and
$\mathcal R_{\mathrm{eff}}$ yields the coupled nonlinear angular equations
without any small-angle approximation:
\begin{align}
\ddot\varphi+\Gamma\dot\varphi
&+2\cot\vartheta\,\dot\vartheta\dot\varphi
-2\gamma A\dot\vartheta
+\gamma\cot\vartheta
(\dot H_x\cos\varphi+\dot H_y\sin\varphi)
-\gamma^2AB
+\frac{6\gamma^2K_{\mathrm{in}}}{\chi_\perp}
\sin^4\vartheta\sin6\varphi=0,
\label{eq:fullphi}\\
\ddot\vartheta+\Gamma\dot\vartheta
&-\sin\vartheta\cos\vartheta\,\dot\varphi^2
+\gamma(\dot H_x\sin\varphi-\dot H_y\cos\varphi)
+2\gamma\sin^2\vartheta\,A\dot\varphi
+\gamma^2\sin\vartheta\cos\vartheta\,A^2
\nonumber\\
&-\frac{\gamma^2}{\chi_\perp}\sin\vartheta\cos\vartheta
[2K_{\mathrm{out}}+6K_{\mathrm{in}}\sin^4\vartheta\cos6\varphi]=0.
\label{eq:fulltheta}
\end{align}

Because $K_{\mathrm{out}}\gg K_{\mathrm{in}}$, out-of-plane excursions remain
small. Substituting $\vartheta(t)=\pi/2+\vartheta_1(t)$ with
$|\vartheta_1|\ll1$ while keeping the full nonlinear dependence on
$\varphi(t)$, we expand $\mathcal L_{\mathrm{eff}}$ through second order in
$\vartheta_1$:
\begin{equation}
\begin{aligned}
\mathcal L_{\mathrm{eff}}={}&
\frac{\chi_\perp}{2\gamma^2}
\bigl[\dot\varphi^2+\dot\vartheta_1^2
+2\gamma B\dot\vartheta_1+\gamma^2B^2
-2\gamma\vartheta_1A\dot\varphi
+\vartheta_1^2(\gamma^2A^2-\dot\varphi^2)\bigr]\\
&-K_{\mathrm{out}}\vartheta_1^2
+K_{\mathrm{in}}(1-3\vartheta_1^2)\cos6\varphi
+O(\vartheta_1^3).
\end{aligned}
\label{eq:appexpanded}
\end{equation}
To the same accuracy, $\mathcal R_{\mathrm{eff}}=
\chi_\perp\Gamma(\dot\vartheta_1^2+\dot\varphi^2)/(2\gamma^2)+O(\vartheta_1^2)$.
Varying Eq.~\eqref{eq:appexpanded} with respect to $\varphi$ and $\vartheta_1$
gives Eqs.~\eqref{eq:smallphi} and~\eqref{eq:smalltheta} of the main text.
Notice that the centrifugal-like term $\vartheta_1\dot\varphi^2$ must be
retained in the polar equation because $\dot\varphi$ can be large during
barrier-crossing rotations even though $|\vartheta_1|\ll1$.

\subsection{Static barrier and linearized resonance modes}

For a static longitudinal field $H_x=H_0$, $H_y=0$, setting $\vartheta=\pi/2$
in Eq.~\eqref{eq:ueff} gives the in-plane effective potential
\begin{equation}
U_{\mathrm{eff}}(\pi/2,\varphi)
=-K_{\mathrm{in}}\cos6\varphi
-\frac{\chi_\perp H_0^2}{2}\sin^2\varphi.
\label{eq:appplanarpotential}
\end{equation}
Its second derivative at the initial alignment $\varphi=0$ is
\begin{equation}
\left.\frac{\partial^2U_{\mathrm{eff}}}{\partial\varphi^2}
\right|_{\vartheta=\pi/2,\varphi=0}
=36K_{\mathrm{in}}-\chi_\perp H_0^2
=\chi_\perp(H_c^2-H_0^2),
\label{eq:appcurvature}
\end{equation}
which vanishes at the local-instability field
$H_c=6\sqrt{K_{\mathrm{in}}/\chi_\perp}$ [Eq.~\eqref{eq:scales}]. Using the
trigonometric identity $\sin6\varphi=\sin2\varphi(3-4\sin^2 2\varphi)$, the
stationarity condition $\partial U_{\mathrm{eff}}(\pi/2,\varphi)/\partial\varphi=0$
factors into
\begin{equation}
\sin2\varphi\left[
3\left(1-\frac{H_0^2}{H_c^2}\right)
-4\sin^22\varphi\right]=0.
\label{eq:appstationary}
\end{equation}
For $0\le H_0<H_c$, the bracketed factor vanishes at two angles in
$(0,\pi/2)$: the saddle point $\varphi_b$ separating the initial well from
the neighboring field-favored minimum $\varphi_f$,
\begin{equation}
\varphi_b=\frac12\arcsin\left[
\frac{\sqrt3}{2}\sqrt{1-\frac{H_0^2}{H_c^2}}\right],
\qquad \varphi_f=\frac{\pi}{2}-\varphi_b.
\label{eq:appbiasangles}
\end{equation}
Evaluating $U_{\mathrm{eff}}(\pi/2,\varphi_b)-U_{\mathrm{eff}}(\pi/2,0)$
yields the static escape barrier
\begin{equation}
\Delta U_b=K_{\mathrm{in}}\left[
1-9\frac{H_0^2}{H_c^2}
+\left(1+3\frac{H_0^2}{H_c^2}\right)^{3/2}\right].
\label{eq:appbiasbarrier}
\end{equation}
Equations~\eqref{eq:appbiasangles} and~\eqref{eq:appbiasbarrier} determine
the static curves in Fig.~\ref{fig:figure2}(c) and the field-shifted minimum
shown in Fig.~\ref{fig:figure3}(b).

Finally, linearizing Eqs.~\eqref{eq:smallphi} and~\eqref{eq:smalltheta}
around $\varphi=\vartheta_1=0$ under a static longitudinal bias $H_0<H_c$
gives the coupled small-amplitude equations
\begin{equation}
\begin{aligned}
\ddot\varphi+\Gamma\dot\varphi+
\left(\frac{36\gamma^2K_{\mathrm{in}}}{\chi_\perp}-\gamma^2H_0^2\right)\varphi
-2\gamma H_0\dot\vartheta_1&=0,\\
\ddot\vartheta_1+\Gamma\dot\vartheta_1+
\left[\frac{\gamma^2}{\chi_\perp}(2K_{\mathrm{out}}+6K_{\mathrm{in}})
-\gamma^2H_0^2\right]\vartheta_1
+2\gamma H_0\dot\varphi&=0.
\end{aligned}
\label{eq:applinearmodes}
\end{equation}
In the undamped limit ($\Gamma=0$), the normal-mode angular frequencies $\nu$
satisfy
\begin{equation}
\left[\frac{\gamma^2}{\chi_\perp}(36K_{\mathrm{in}})
-\gamma^2H_0^2-\nu^2\right]
\left[\frac{\gamma^2}{\chi_\perp}
(2K_{\mathrm{out}}+6K_{\mathrm{in}})
-\gamma^2H_0^2-\nu^2\right]
-4\gamma^2H_0^2\nu^2=0.
\label{eq:biasmodes}
\end{equation}
At $H_0=0$, the two modes decouple into the zero-field in-plane frequency
$\omega_{\parallel}=\gamma\sqrt{36K_{\mathrm{in}}/\chi_\perp}=\gamma H_c$
[$f_{\parallel}=\omega_{\parallel}/(2\pi)$] and out-of-plane frequency
$\omega_{\perp}=\gamma\sqrt{(2K_{\mathrm{out}}+6K_{\mathrm{in}})/\chi_\perp}$
[$f_{\perp}=\omega_{\perp}/(2\pi)$]. At $H_0=H_c$, the first bracket
vanishes at $\nu=0$, so the lower hybrid mode softens completely, marking
the loss of local stability of the aligned state.

\putbib
\end{bibunit}

\begin{thebibliography}{58}%
\makeatletter
\providecommand \@ifxundefined [1]{%
 \@ifx{#1\undefined}
}%
\providecommand \@ifnum [1]{%
 \ifnum #1\expandafter \@firstoftwo
 \else \expandafter \@secondoftwo
 \fi
}%
\providecommand \@ifx [1]{%
 \ifx #1\expandafter \@firstoftwo
 \else \expandafter \@secondoftwo
 \fi
}%
\providecommand \natexlab [1]{#1}%
\providecommand \enquote  [1]{``#1''}%
\providecommand \bibnamefont  [1]{#1}%
\providecommand \bibfnamefont [1]{#1}%
\providecommand \citenamefont [1]{#1}%
\providecommand \href@noop [0]{\@secondoftwo}%
\providecommand \href [0]{\begingroup \@sanitize@url \@href}%
\providecommand \@href[1]{\@@startlink{#1}\@@href}%
\providecommand \@@href[1]{\endgroup#1\@@endlink}%
\providecommand \@sanitize@url [0]{\catcode `\\12\catcode `\$12\catcode
  `\&12\catcode `\#12\catcode `\^12\catcode `\_12\catcode `\%12\relax}%
\providecommand \@@startlink[1]{}%
\providecommand \@@endlink[0]{}%
\providecommand \url  [0]{\begingroup\@sanitize@url \@url }%
\providecommand \@url [1]{\endgroup\@href {#1}{\urlprefix }}%
\providecommand \urlprefix  [0]{URL }%
\providecommand \Eprint [0]{\href }%
\providecommand \doibase [0]{https://doi.org/}%
\providecommand \selectlanguage [0]{\@gobble}%
\providecommand \bibinfo  [0]{\@secondoftwo}%
\providecommand \bibfield  [0]{\@secondoftwo}%
\providecommand \translation [1]{[#1]}%
\providecommand \BibitemOpen [0]{}%
\providecommand \bibitemStop [0]{}%
\providecommand \bibitemNoStop [0]{.\EOS\space}%
\providecommand \EOS [0]{\spacefactor3000\relax}%
\providecommand \BibitemShut  [1]{\csname bibitem#1\endcsname}%
\let\auto@bib@innerbib\@empty
\bibitem [{\citenamefont {Jungwirth}\ \emph {et~al.}(2016)\citenamefont
  {Jungwirth}, \citenamefont {Marti}, \citenamefont {Wadley},\ and\
  \citenamefont {Wunderlich}}]{jungwirth2016}%
  \BibitemOpen
  \bibfield  {author} {\bibinfo {author} {\bibfnamefont {T.}~\bibnamefont
  {Jungwirth}}, \bibinfo {author} {\bibfnamefont {X.}~\bibnamefont {Marti}},
  \bibinfo {author} {\bibfnamefont {P.}~\bibnamefont {Wadley}},\ and\ \bibinfo
  {author} {\bibfnamefont {J.}~\bibnamefont {Wunderlich}},\ }\href
  {https://doi.org/10.1038/nnano.2016.18} {\bibfield  {journal} {\bibinfo
  {journal} {Nat. Nanotechnol.}\ }\textbf {\bibinfo {volume} {11}},\ \bibinfo
  {pages} {231} (\bibinfo {year} {2016})}\BibitemShut {NoStop}%
\bibitem [{\citenamefont {Baltz}\ \emph {et~al.}(2018)\citenamefont {Baltz},
  \citenamefont {Manchon}, \citenamefont {Tsoi}, \citenamefont {Moriyama},
  \citenamefont {Ono},\ and\ \citenamefont {Tserkovnyak}}]{baltz2018}%
  \BibitemOpen
  \bibfield  {author} {\bibinfo {author} {\bibfnamefont {V.}~\bibnamefont
  {Baltz}}, \bibinfo {author} {\bibfnamefont {A.}~\bibnamefont {Manchon}},
  \bibinfo {author} {\bibfnamefont {M.}~\bibnamefont {Tsoi}}, \bibinfo {author}
  {\bibfnamefont {T.}~\bibnamefont {Moriyama}}, \bibinfo {author}
  {\bibfnamefont {T.}~\bibnamefont {Ono}},\ and\ \bibinfo {author}
  {\bibfnamefont {Y.}~\bibnamefont {Tserkovnyak}},\ }\href
  {https://doi.org/10.1103/RevModPhys.90.015005} {\bibfield  {journal}
  {\bibinfo  {journal} {Rev. Mod. Phys.}\ }\textbf {\bibinfo {volume} {90}},\
  \bibinfo {pages} {015005} (\bibinfo {year} {2018})}\BibitemShut {NoStop}%
\bibitem [{\citenamefont {Turov}(1965)}]{turov1965}%
  \BibitemOpen
  \bibfield  {author} {\bibinfo {author} {\bibfnamefont {E.~A.}\ \bibnamefont
  {Turov}},\ }\href
  {https://openlibrary.org/books/OL5933794M/Physical_properties_of_magnetically_ordered_crystals}
  {\emph {\bibinfo {title} {Physical Properties of Magnetically Ordered
  Crystals}}}\ (\bibinfo  {publisher} {Academic Press},\ \bibinfo {address}
  {New York},\ \bibinfo {year} {1965})\BibitemShut {NoStop}%
\bibitem [{\citenamefont {Akhiezer}\ \emph {et~al.}(1968)\citenamefont
  {Akhiezer}, \citenamefont {Bar'yakhtar},\ and\ \citenamefont
  {Peletminskii}}]{akhiezer1968}%
  \BibitemOpen
  \bibfield  {author} {\bibinfo {author} {\bibfnamefont {A.~I.}\ \bibnamefont
  {Akhiezer}}, \bibinfo {author} {\bibfnamefont {V.~G.}\ \bibnamefont
  {Bar'yakhtar}},\ and\ \bibinfo {author} {\bibfnamefont {S.~V.}\ \bibnamefont
  {Peletminskii}},\ }\href
  {https://openlibrary.org/books/OL5616110M/Spin_waves.} {\emph {\bibinfo
  {title} {Spin Waves}}}\ (\bibinfo  {publisher} {North-Holland},\ \bibinfo
  {address} {Amsterdam},\ \bibinfo {year} {1968})\BibitemShut {NoStop}%
\bibitem [{\citenamefont {Andreev}\ and\ \citenamefont
  {Marchenko}(1980)}]{andreev1980}%
  \BibitemOpen
  \bibfield  {author} {\bibinfo {author} {\bibfnamefont {A.~F.}\ \bibnamefont
  {Andreev}}\ and\ \bibinfo {author} {\bibfnamefont {V.~I.}\ \bibnamefont
  {Marchenko}},\ }\href {https://doi.org/10.1070/PU1980v023n01ABEH004859}
  {\bibfield  {journal} {\bibinfo  {journal} {Sov. Phys. Usp.}\ }\textbf
  {\bibinfo {volume} {23}},\ \bibinfo {pages} {21} (\bibinfo {year}
  {1980})}\BibitemShut {NoStop}%
\bibitem [{\citenamefont {Turov}\ \emph {et~al.}(2001)\citenamefont {Turov},
  \citenamefont {Kolchanov}, \citenamefont {Men'shenin}, \citenamefont
  {Mirsaev},\ and\ \citenamefont {Nikolaev}}]{turov2001}%
  \BibitemOpen
  \bibfield  {author} {\bibinfo {author} {\bibfnamefont {E.~A.}\ \bibnamefont
  {Turov}}, \bibinfo {author} {\bibfnamefont {A.~V.}\ \bibnamefont
  {Kolchanov}}, \bibinfo {author} {\bibfnamefont {V.~V.}\ \bibnamefont
  {Men'shenin}}, \bibinfo {author} {\bibfnamefont {I.~F.}\ \bibnamefont
  {Mirsaev}},\ and\ \bibinfo {author} {\bibfnamefont {V.~V.}\ \bibnamefont
  {Nikolaev}},\ }\href
  {https://www.imp.uran.ru/?q=ru/content/simmetriya-i-fizicheskie-svoystva-antiferromagnetikov}
  {\emph {\bibinfo {title} {Symmetry and Physical Properties of
  Antiferromagnets}}}\ (\bibinfo  {publisher} {Fizmatlit},\ \bibinfo {address}
  {Moscow},\ \bibinfo {year} {2001})\BibitemShut {NoStop}%
\bibitem [{\citenamefont {Wang}\ \emph {et~al.}(2014)\citenamefont {Wang},
  \citenamefont {Du}, \citenamefont {Hammel},\ and\ \citenamefont
  {Yang}}]{wang2014}%
  \BibitemOpen
  \bibfield  {author} {\bibinfo {author} {\bibfnamefont {H.}~\bibnamefont
  {Wang}}, \bibinfo {author} {\bibfnamefont {C.}~\bibnamefont {Du}}, \bibinfo
  {author} {\bibfnamefont {P.~C.}\ \bibnamefont {Hammel}},\ and\ \bibinfo
  {author} {\bibfnamefont {F.}~\bibnamefont {Yang}},\ }\href
  {https://doi.org/10.1103/PhysRevLett.113.097202} {\bibfield  {journal}
  {\bibinfo  {journal} {Phys. Rev. Lett.}\ }\textbf {\bibinfo {volume} {113}},\
  \bibinfo {pages} {097202} (\bibinfo {year} {2014})}\BibitemShut {NoStop}%
\bibitem [{\citenamefont {Lee}\ \emph {et~al.}(2021)\citenamefont {Lee},
  \citenamefont {Lee}, \citenamefont {Yang}, \citenamefont {Mishra},
  \citenamefont {Kim}, \citenamefont {Liu}, \citenamefont {Xiong},
  \citenamefont {Kim}, \citenamefont {Lee},\ and\ \citenamefont
  {Yang}}]{lee2021}%
  \BibitemOpen
  \bibfield  {author} {\bibinfo {author} {\bibfnamefont {K.}~\bibnamefont
  {Lee}}, \bibinfo {author} {\bibfnamefont {D.-K.}\ \bibnamefont {Lee}},
  \bibinfo {author} {\bibfnamefont {D.}~\bibnamefont {Yang}}, \bibinfo {author}
  {\bibfnamefont {R.}~\bibnamefont {Mishra}}, \bibinfo {author} {\bibfnamefont
  {D.-J.}\ \bibnamefont {Kim}}, \bibinfo {author} {\bibfnamefont
  {S.}~\bibnamefont {Liu}}, \bibinfo {author} {\bibfnamefont {Q.}~\bibnamefont
  {Xiong}}, \bibinfo {author} {\bibfnamefont {S.~K.}\ \bibnamefont {Kim}},
  \bibinfo {author} {\bibfnamefont {K.-J.}\ \bibnamefont {Lee}},\ and\ \bibinfo
  {author} {\bibfnamefont {H.}~\bibnamefont {Yang}},\ }\href
  {https://doi.org/10.1038/s41565-021-00983-4} {\bibfield  {journal} {\bibinfo
  {journal} {Nat. Nanotechnol.}\ }\textbf {\bibinfo {volume} {16}},\ \bibinfo
  {pages} {1337} (\bibinfo {year} {2021})}\BibitemShut {NoStop}%
\bibitem [{\citenamefont {Qiu}\ \emph {et~al.}(2025)\citenamefont {Qiu},
  \citenamefont {Franke}, \citenamefont {Tian}, \citenamefont {Ka\v{s}par},
  \citenamefont {Rouzegar}, \citenamefont {Gueckstock}, \citenamefont {Wu},
  \citenamefont {Zhu}, \citenamefont {Jin}, \citenamefont {Xu}, \citenamefont
  {Seifert}, \citenamefont {Wu}, \citenamefont {Brouwer},\ and\ \citenamefont
  {Kampfrath}}]{qiu2025}%
  \BibitemOpen
  \bibfield  {author} {\bibinfo {author} {\bibfnamefont {H.}~\bibnamefont
  {Qiu}}, \bibinfo {author} {\bibfnamefont {O.}~\bibnamefont {Franke}},
  \bibinfo {author} {\bibfnamefont {Y.}~\bibnamefont {Tian}}, \bibinfo {author}
  {\bibfnamefont {Z.}~\bibnamefont {Ka\v{s}par}}, \bibinfo {author}
  {\bibfnamefont {R.}~\bibnamefont {Rouzegar}}, \bibinfo {author}
  {\bibfnamefont {O.}~\bibnamefont {Gueckstock}}, \bibinfo {author}
  {\bibfnamefont {J.}~\bibnamefont {Wu}}, \bibinfo {author} {\bibfnamefont
  {M.}~\bibnamefont {Zhu}}, \bibinfo {author} {\bibfnamefont {B.}~\bibnamefont
  {Jin}}, \bibinfo {author} {\bibfnamefont {Y.}~\bibnamefont {Xu}}, \bibinfo
  {author} {\bibfnamefont {T.~S.}\ \bibnamefont {Seifert}}, \bibinfo {author}
  {\bibfnamefont {D.}~\bibnamefont {Wu}}, \bibinfo {author} {\bibfnamefont
  {P.~W.}\ \bibnamefont {Brouwer}},\ and\ \bibinfo {author} {\bibfnamefont
  {T.}~\bibnamefont {Kampfrath}},\ }\href {https://doi.org/10.1103/mk8h-yzkj}
  {\bibfield  {journal} {\bibinfo  {journal} {Phys. Rev. Lett.}\ }\textbf
  {\bibinfo {volume} {135}},\ \bibinfo {pages} {176703} (\bibinfo {year}
  {2025})}\BibitemShut {NoStop}%
\bibitem [{\citenamefont {Meer}\ \emph {et~al.}(2023)\citenamefont {Meer},
  \citenamefont {Gomonay}, \citenamefont {Wittmann},\ and\ \citenamefont
  {Kl\"aui}}]{meer2023}%
  \BibitemOpen
  \bibfield  {author} {\bibinfo {author} {\bibfnamefont {H.}~\bibnamefont
  {Meer}}, \bibinfo {author} {\bibfnamefont {O.}~\bibnamefont {Gomonay}},
  \bibinfo {author} {\bibfnamefont {A.}~\bibnamefont {Wittmann}},\ and\
  \bibinfo {author} {\bibfnamefont {M.}~\bibnamefont {Kl\"aui}},\ }\href
  {https://doi.org/10.1063/5.0135079} {\bibfield  {journal} {\bibinfo
  {journal} {Appl. Phys. Lett.}\ }\textbf {\bibinfo {volume} {122}},\ \bibinfo
  {pages} {080502} (\bibinfo {year} {2023})}\BibitemShut {NoStop}%
\bibitem [{\citenamefont {Schippers}\ \emph {et~al.}(2022)\citenamefont
  {Schippers}, \citenamefont {Grzybowski}, \citenamefont {Rubi}, \citenamefont
  {Bal}, \citenamefont {Kools}, \citenamefont {Duine}, \citenamefont
  {Zeitler},\ and\ \citenamefont {Swagten}}]{schippers2022}%
  \BibitemOpen
  \bibfield  {author} {\bibinfo {author} {\bibfnamefont {C.~F.}\ \bibnamefont
  {Schippers}}, \bibinfo {author} {\bibfnamefont {M.~J.}\ \bibnamefont
  {Grzybowski}}, \bibinfo {author} {\bibfnamefont {K.}~\bibnamefont {Rubi}},
  \bibinfo {author} {\bibfnamefont {M.~E.}\ \bibnamefont {Bal}}, \bibinfo
  {author} {\bibfnamefont {T.~J.}\ \bibnamefont {Kools}}, \bibinfo {author}
  {\bibfnamefont {R.~A.}\ \bibnamefont {Duine}}, \bibinfo {author}
  {\bibfnamefont {U.}~\bibnamefont {Zeitler}},\ and\ \bibinfo {author}
  {\bibfnamefont {H.~J.~M.}\ \bibnamefont {Swagten}},\ }\href
  {https://doi.org/10.1103/PhysRevB.106.174434} {\bibfield  {journal} {\bibinfo
   {journal} {Phys. Rev. B}\ }\textbf {\bibinfo {volume} {106}},\ \bibinfo
  {pages} {174434} (\bibinfo {year} {2022})}\BibitemShut {NoStop}%
\bibitem [{\citenamefont {Tiwari}\ \emph {et~al.}(2026)\citenamefont {Tiwari},
  \citenamefont {Kushwah}, \citenamefont {Joshi}, \citenamefont {Pandey},
  \citenamefont {Mondal}, \citenamefont {Kshirsagar}, \citenamefont {Hazra},
  \citenamefont {Parvathy},\ and\ \citenamefont {Prabhu}}]{tiwari2026}%
  \BibitemOpen
  \bibfield  {author} {\bibinfo {author} {\bibfnamefont {S.}~\bibnamefont
  {Tiwari}}, \bibinfo {author} {\bibfnamefont {A.~H.}\ \bibnamefont {Kushwah}},
  \bibinfo {author} {\bibfnamefont {S.}~\bibnamefont {Joshi}}, \bibinfo
  {author} {\bibfnamefont {A.}~\bibnamefont {Pandey}}, \bibinfo {author}
  {\bibfnamefont {A.}~\bibnamefont {Mondal}}, \bibinfo {author} {\bibfnamefont
  {A.}~\bibnamefont {Kshirsagar}}, \bibinfo {author} {\bibfnamefont
  {S.}~\bibnamefont {Hazra}}, \bibinfo {author} {\bibfnamefont {J.~P.}\
  \bibnamefont {Parvathy}},\ and\ \bibinfo {author} {\bibfnamefont {S.~S.}\
  \bibnamefont {Prabhu}},\ }\href {https://doi.org/10.1016/j.physb.2026.418971}
  {\bibfield  {journal} {\bibinfo  {journal} {Physica B}\ }\textbf {\bibinfo
  {volume} {739}},\ \bibinfo {pages} {418971} (\bibinfo {year}
  {2026})}\BibitemShut {NoStop}%
\bibitem [{\citenamefont {Rooksby}(1948)}]{rooksby1948}%
  \BibitemOpen
  \bibfield  {author} {\bibinfo {author} {\bibfnamefont {H.~P.}\ \bibnamefont
  {Rooksby}},\ }\href {https://doi.org/10.1107/S0365110X48000612} {\bibfield
  {journal} {\bibinfo  {journal} {Acta Crystallogr.}\ }\textbf {\bibinfo
  {volume} {1}},\ \bibinfo {pages} {226} (\bibinfo {year} {1948})}\BibitemShut
  {NoStop}%
\bibitem [{\citenamefont {Shull}\ \emph {et~al.}(1951)\citenamefont {Shull},
  \citenamefont {Strauser},\ and\ \citenamefont {Wollan}}]{shull1951}%
  \BibitemOpen
  \bibfield  {author} {\bibinfo {author} {\bibfnamefont {C.~G.}\ \bibnamefont
  {Shull}}, \bibinfo {author} {\bibfnamefont {W.~A.}\ \bibnamefont
  {Strauser}},\ and\ \bibinfo {author} {\bibfnamefont {E.~O.}\ \bibnamefont
  {Wollan}},\ }\href {https://doi.org/10.1103/PhysRev.83.333} {\bibfield
  {journal} {\bibinfo  {journal} {Phys. Rev.}\ }\textbf {\bibinfo {volume}
  {83}},\ \bibinfo {pages} {333} (\bibinfo {year} {1951})}\BibitemShut
  {NoStop}%
\bibitem [{\citenamefont {Smart}\ and\ \citenamefont
  {Greenwald}(1951)}]{greenwald1951}%
  \BibitemOpen
  \bibfield  {author} {\bibinfo {author} {\bibfnamefont {J.~S.}\ \bibnamefont
  {Smart}}\ and\ \bibinfo {author} {\bibfnamefont {S.}~\bibnamefont
  {Greenwald}},\ }\href {https://doi.org/10.1103/PhysRev.82.113} {\bibfield
  {journal} {\bibinfo  {journal} {Phys. Rev.}\ }\textbf {\bibinfo {volume}
  {82}},\ \bibinfo {pages} {113} (\bibinfo {year} {1951})}\BibitemShut
  {NoStop}%
\bibitem [{\citenamefont {Kondoh}\ \emph {et~al.}(1958)\citenamefont {Kondoh},
  \citenamefont {Uchida}, \citenamefont {Nakazumi},\ and\ \citenamefont
  {Nagamiya}}]{kondoh1958}%
  \BibitemOpen
  \bibfield  {author} {\bibinfo {author} {\bibfnamefont {H.}~\bibnamefont
  {Kondoh}}, \bibinfo {author} {\bibfnamefont {E.}~\bibnamefont {Uchida}},
  \bibinfo {author} {\bibfnamefont {Y.}~\bibnamefont {Nakazumi}},\ and\
  \bibinfo {author} {\bibfnamefont {T.}~\bibnamefont {Nagamiya}},\ }\href
  {https://doi.org/10.1143/JPSJ.13.579} {\bibfield  {journal} {\bibinfo
  {journal} {J. Phys. Soc. Jpn.}\ }\textbf {\bibinfo {volume} {13}},\ \bibinfo
  {pages} {579} (\bibinfo {year} {1958})}\BibitemShut {NoStop}%
\bibitem [{\citenamefont {Roth}(1960)}]{roth1960}%
  \BibitemOpen
  \bibfield  {author} {\bibinfo {author} {\bibfnamefont {W.~L.}\ \bibnamefont
  {Roth}},\ }\href {https://doi.org/10.1063/1.1735486} {\bibfield  {journal}
  {\bibinfo  {journal} {J. Appl. Phys.}\ }\textbf {\bibinfo {volume} {31}},\
  \bibinfo {pages} {2000} (\bibinfo {year} {1960})}\BibitemShut {NoStop}%
\bibitem [{\citenamefont {Kondoh}(1960)}]{kondoh1960}%
  \BibitemOpen
  \bibfield  {author} {\bibinfo {author} {\bibfnamefont {H.}~\bibnamefont
  {Kondoh}},\ }\href {https://doi.org/10.1143/JPSJ.15.1970} {\bibfield
  {journal} {\bibinfo  {journal} {J. Phys. Soc. Jpn.}\ }\textbf {\bibinfo
  {volume} {15}},\ \bibinfo {pages} {1970} (\bibinfo {year}
  {1960})}\BibitemShut {NoStop}%
\bibitem [{\citenamefont {Gubanov}\ and\ \citenamefont
  {Ellis}(1980)}]{gubanov1980}%
  \BibitemOpen
  \bibfield  {author} {\bibinfo {author} {\bibfnamefont {V.~A.}\ \bibnamefont
  {Gubanov}}\ and\ \bibinfo {author} {\bibfnamefont {D.~E.}\ \bibnamefont
  {Ellis}},\ }\href {https://doi.org/10.1103/PhysRevLett.44.1633} {\bibfield
  {journal} {\bibinfo  {journal} {Phys. Rev. Lett.}\ }\textbf {\bibinfo
  {volume} {44}},\ \bibinfo {pages} {1633} (\bibinfo {year}
  {1980})}\BibitemShut {NoStop}%
\bibitem [{\citenamefont {Yamada}(1963)}]{yamada1963}%
  \BibitemOpen
  \bibfield  {author} {\bibinfo {author} {\bibfnamefont {T.}~\bibnamefont
  {Yamada}},\ }\href {https://doi.org/10.1143/JPSJ.18.520} {\bibfield
  {journal} {\bibinfo  {journal} {J. Phys. Soc. Jpn.}\ }\textbf {\bibinfo
  {volume} {18}},\ \bibinfo {pages} {520} (\bibinfo {year} {1963})}\BibitemShut
  {NoStop}%
\bibitem [{\citenamefont {Yamada}(1966)}]{yamada1966theory}%
  \BibitemOpen
  \bibfield  {author} {\bibinfo {author} {\bibfnamefont {T.}~\bibnamefont
  {Yamada}},\ }\href {https://doi.org/10.1143/JPSJ.21.664} {\bibfield
  {journal} {\bibinfo  {journal} {J. Phys. Soc. Jpn.}\ }\textbf {\bibinfo
  {volume} {21}},\ \bibinfo {pages} {664} (\bibinfo {year} {1966})}\BibitemShut
  {NoStop}%
\bibitem [{\citenamefont {Yamada}\ \emph {et~al.}(1966)\citenamefont {Yamada},
  \citenamefont {Saito},\ and\ \citenamefont
  {Shimomura}}]{yamada1966experiment}%
  \BibitemOpen
  \bibfield  {author} {\bibinfo {author} {\bibfnamefont {T.}~\bibnamefont
  {Yamada}}, \bibinfo {author} {\bibfnamefont {S.}~\bibnamefont {Saito}},\ and\
  \bibinfo {author} {\bibfnamefont {Y.}~\bibnamefont {Shimomura}},\ }\href
  {https://doi.org/10.1143/JPSJ.21.672} {\bibfield  {journal} {\bibinfo
  {journal} {J. Phys. Soc. Jpn.}\ }\textbf {\bibinfo {volume} {21}},\ \bibinfo
  {pages} {672} (\bibinfo {year} {1966})}\BibitemShut {NoStop}%
\bibitem [{\citenamefont {Pomjakushin}(2024)}]{pomjakushin2024}%
  \BibitemOpen
  \bibfield  {author} {\bibinfo {author} {\bibfnamefont {V.}~\bibnamefont
  {Pomjakushin}},\ }\href {https://doi.org/10.1107/S205252062400756X}
  {\bibfield  {journal} {\bibinfo  {journal} {Acta Crystallogr. B}\ }\textbf
  {\bibinfo {volume} {80}},\ \bibinfo {pages} {385} (\bibinfo {year}
  {2024})}\BibitemShut {NoStop}%
\bibitem [{\citenamefont {Weber}\ \emph {et~al.}(2003)\citenamefont {Weber},
  \citenamefont {Ohldag}, \citenamefont {Gomonaj},\ and\ \citenamefont
  {Hillebrecht}}]{weber2003}%
  \BibitemOpen
  \bibfield  {author} {\bibinfo {author} {\bibfnamefont {N.~B.}\ \bibnamefont
  {Weber}}, \bibinfo {author} {\bibfnamefont {H.}~\bibnamefont {Ohldag}},
  \bibinfo {author} {\bibfnamefont {H.}~\bibnamefont {Gomonaj}},\ and\ \bibinfo
  {author} {\bibfnamefont {F.~U.}\ \bibnamefont {Hillebrecht}},\ }\href
  {https://doi.org/10.1103/PhysRevLett.91.237205} {\bibfield  {journal}
  {\bibinfo  {journal} {Phys. Rev. Lett.}\ }\textbf {\bibinfo {volume} {91}},\
  \bibinfo {pages} {237205} (\bibinfo {year} {2003})}\BibitemShut {NoStop}%
\bibitem [{\citenamefont {Uchida}\ \emph {et~al.}(1967)\citenamefont {Uchida},
  \citenamefont {Fukuoka}, \citenamefont {Kondoh}, \citenamefont {Takeda},
  \citenamefont {Nakazumi},\ and\ \citenamefont {Nagamiya}}]{uchida1967}%
  \BibitemOpen
  \bibfield  {author} {\bibinfo {author} {\bibfnamefont {E.}~\bibnamefont
  {Uchida}}, \bibinfo {author} {\bibfnamefont {N.}~\bibnamefont {Fukuoka}},
  \bibinfo {author} {\bibfnamefont {H.}~\bibnamefont {Kondoh}}, \bibinfo
  {author} {\bibfnamefont {T.}~\bibnamefont {Takeda}}, \bibinfo {author}
  {\bibfnamefont {Y.}~\bibnamefont {Nakazumi}},\ and\ \bibinfo {author}
  {\bibfnamefont {T.}~\bibnamefont {Nagamiya}},\ }\href
  {https://doi.org/10.1143/JPSJ.23.1197} {\bibfield  {journal} {\bibinfo
  {journal} {J. Phys. Soc. Jpn.}\ }\textbf {\bibinfo {volume} {23}},\ \bibinfo
  {pages} {1197} (\bibinfo {year} {1967})}\BibitemShut {NoStop}%
\bibitem [{\citenamefont {Bartel}\ and\ \citenamefont
  {Morosin}(1971)}]{bartel1971}%
  \BibitemOpen
  \bibfield  {author} {\bibinfo {author} {\bibfnamefont {L.~C.}\ \bibnamefont
  {Bartel}}\ and\ \bibinfo {author} {\bibfnamefont {B.}~\bibnamefont
  {Morosin}},\ }\href {https://doi.org/10.1103/PhysRevB.3.1039} {\bibfield
  {journal} {\bibinfo  {journal} {Phys. Rev. B}\ }\textbf {\bibinfo {volume}
  {3}},\ \bibinfo {pages} {1039} (\bibinfo {year} {1971})}\BibitemShut
  {NoStop}%
\bibitem [{\citenamefont {Hutchings}\ and\ \citenamefont
  {Samuelsen}(1972)}]{hutchings1972}%
  \BibitemOpen
  \bibfield  {author} {\bibinfo {author} {\bibfnamefont {M.~T.}\ \bibnamefont
  {Hutchings}}\ and\ \bibinfo {author} {\bibfnamefont {E.~J.}\ \bibnamefont
  {Samuelsen}},\ }\href {https://doi.org/10.1103/PhysRevB.6.3447} {\bibfield
  {journal} {\bibinfo  {journal} {Phys. Rev. B}\ }\textbf {\bibinfo {volume}
  {6}},\ \bibinfo {pages} {3447} (\bibinfo {year} {1972})}\BibitemShut
  {NoStop}%
\bibitem [{\citenamefont {Kittel}(1951)}]{kittel1951}%
  \BibitemOpen
  \bibfield  {author} {\bibinfo {author} {\bibfnamefont {C.}~\bibnamefont
  {Kittel}},\ }\href {https://doi.org/10.1103/PhysRev.82.565} {\bibfield
  {journal} {\bibinfo  {journal} {Phys. Rev.}\ }\textbf {\bibinfo {volume}
  {82}},\ \bibinfo {pages} {565} (\bibinfo {year} {1951})}\BibitemShut
  {NoStop}%
\bibitem [{\citenamefont {Nagamiya}(1951)}]{nagamiya1951}%
  \BibitemOpen
  \bibfield  {author} {\bibinfo {author} {\bibfnamefont {T.}~\bibnamefont
  {Nagamiya}},\ }\href {https://doi.org/10.1143/PTP/6.3.342} {\bibfield
  {journal} {\bibinfo  {journal} {Prog. Theor. Phys.}\ }\textbf {\bibinfo
  {volume} {6}},\ \bibinfo {pages} {342} (\bibinfo {year} {1951})}\BibitemShut
  {NoStop}%
\bibitem [{\citenamefont {Nagamiya}\ \emph {et~al.}(1955)\citenamefont
  {Nagamiya}, \citenamefont {Yosida},\ and\ \citenamefont
  {Kubo}}]{nagamiya1955}%
  \BibitemOpen
  \bibfield  {author} {\bibinfo {author} {\bibfnamefont {T.}~\bibnamefont
  {Nagamiya}}, \bibinfo {author} {\bibfnamefont {K.}~\bibnamefont {Yosida}},\
  and\ \bibinfo {author} {\bibfnamefont {R.}~\bibnamefont {Kubo}},\ }\href
  {https://doi.org/10.1080/00018735500101154} {\bibfield  {journal} {\bibinfo
  {journal} {Adv. Phys.}\ }\textbf {\bibinfo {volume} {4}},\ \bibinfo {pages}
  {1} (\bibinfo {year} {1955})}\BibitemShut {NoStop}%
\bibitem [{\citenamefont {Kanamori}\ and\ \citenamefont
  {Yosida}(1955)}]{kanamori1955}%
  \BibitemOpen
  \bibfield  {author} {\bibinfo {author} {\bibfnamefont {J.}~\bibnamefont
  {Kanamori}}\ and\ \bibinfo {author} {\bibfnamefont {K.}~\bibnamefont
  {Yosida}},\ }\href {https://doi.org/10.1143/PTP.14.423} {\bibfield  {journal}
  {\bibinfo  {journal} {Prog. Theor. Phys.}\ }\textbf {\bibinfo {volume}
  {14}},\ \bibinfo {pages} {423} (\bibinfo {year} {1955})}\BibitemShut
  {NoStop}%
\bibitem [{\citenamefont {Machado}\ \emph {et~al.}(2017)\citenamefont
  {Machado}, \citenamefont {Ribeiro}, \citenamefont {Holanda}, \citenamefont
  {Rodr\'iguez-Su\'arez}, \citenamefont {Azevedo},\ and\ \citenamefont
  {Rezende}}]{machado2017}%
  \BibitemOpen
  \bibfield  {author} {\bibinfo {author} {\bibfnamefont {F.~L.~A.}\
  \bibnamefont {Machado}}, \bibinfo {author} {\bibfnamefont {P.~R.~T.}\
  \bibnamefont {Ribeiro}}, \bibinfo {author} {\bibfnamefont {J.}~\bibnamefont
  {Holanda}}, \bibinfo {author} {\bibfnamefont {R.~L.}\ \bibnamefont
  {Rodr\'iguez-Su\'arez}}, \bibinfo {author} {\bibfnamefont {A.}~\bibnamefont
  {Azevedo}},\ and\ \bibinfo {author} {\bibfnamefont {S.~M.}\ \bibnamefont
  {Rezende}},\ }\href {https://doi.org/10.1103/PhysRevB.95.104418} {\bibfield
  {journal} {\bibinfo  {journal} {Phys. Rev. B}\ }\textbf {\bibinfo {volume}
  {95}},\ \bibinfo {pages} {104418} (\bibinfo {year} {2017})}\BibitemShut
  {NoStop}%
\bibitem [{\citenamefont {Chirac}\ \emph {et~al.}(2020)\citenamefont {Chirac},
  \citenamefont {Chauleau}, \citenamefont {Thibaudeau}, \citenamefont
  {Gomonay},\ and\ \citenamefont {Viret}}]{chirac2020}%
  \BibitemOpen
  \bibfield  {author} {\bibinfo {author} {\bibfnamefont {T.}~\bibnamefont
  {Chirac}}, \bibinfo {author} {\bibfnamefont {J.-Y.}\ \bibnamefont
  {Chauleau}}, \bibinfo {author} {\bibfnamefont {P.}~\bibnamefont
  {Thibaudeau}}, \bibinfo {author} {\bibfnamefont {O.}~\bibnamefont
  {Gomonay}},\ and\ \bibinfo {author} {\bibfnamefont {M.}~\bibnamefont
  {Viret}},\ }\href {https://doi.org/10.1103/PhysRevB.102.134415} {\bibfield
  {journal} {\bibinfo  {journal} {Phys. Rev. B}\ }\textbf {\bibinfo {volume}
  {102}},\ \bibinfo {pages} {134415} (\bibinfo {year} {2020})}\BibitemShut
  {NoStop}%
\bibitem [{\citenamefont {Gribova}\ \emph
  {et~al.}(2026{\natexlab{a}})\citenamefont {Gribova}, \citenamefont
  {Ignatyeva}, \citenamefont {Gusev}, \citenamefont {Zvezdin},\ and\
  \citenamefont {Belotelov}}]{gribova2026apl}%
  \BibitemOpen
  \bibfield  {author} {\bibinfo {author} {\bibfnamefont {N.~I.}\ \bibnamefont
  {Gribova}}, \bibinfo {author} {\bibfnamefont {D.~O.}\ \bibnamefont
  {Ignatyeva}}, \bibinfo {author} {\bibfnamefont {N.~A.}\ \bibnamefont
  {Gusev}}, \bibinfo {author} {\bibfnamefont {A.~K.}\ \bibnamefont {Zvezdin}},\
  and\ \bibinfo {author} {\bibfnamefont {V.~I.}\ \bibnamefont {Belotelov}},\
  }\href {https://doi.org/10.1063/5.0341012} {\bibfield  {journal} {\bibinfo
  {journal} {Appl. Phys. Lett.}\ }\textbf {\bibinfo {volume} {129}},\ \bibinfo
  {pages} {182404} (\bibinfo {year} {2026}{\natexlab{a}})}\BibitemShut
  {NoStop}%
\bibitem [{\citenamefont {Duong}\ \emph {et~al.}(2004)\citenamefont {Duong},
  \citenamefont {Satoh},\ and\ \citenamefont {Fiebig}}]{duong2004}%
  \BibitemOpen
  \bibfield  {author} {\bibinfo {author} {\bibfnamefont {N.~P.}\ \bibnamefont
  {Duong}}, \bibinfo {author} {\bibfnamefont {T.}~\bibnamefont {Satoh}},\ and\
  \bibinfo {author} {\bibfnamefont {M.}~\bibnamefont {Fiebig}},\ }\href
  {https://doi.org/10.1103/PhysRevLett.93.117402} {\bibfield  {journal}
  {\bibinfo  {journal} {Phys. Rev. Lett.}\ }\textbf {\bibinfo {volume} {93}},\
  \bibinfo {pages} {117402} (\bibinfo {year} {2004})}\BibitemShut {NoStop}%
\bibitem [{\citenamefont {Satoh}\ \emph {et~al.}(2010)\citenamefont {Satoh},
  \citenamefont {Cho}, \citenamefont {Iida}, \citenamefont {Shimura},
  \citenamefont {Kuroda}, \citenamefont {Ueda}, \citenamefont {Ueda},
  \citenamefont {Ivanov}, \citenamefont {Nori},\ and\ \citenamefont
  {Fiebig}}]{satoh2010}%
  \BibitemOpen
  \bibfield  {author} {\bibinfo {author} {\bibfnamefont {T.}~\bibnamefont
  {Satoh}}, \bibinfo {author} {\bibfnamefont {S.-J.}\ \bibnamefont {Cho}},
  \bibinfo {author} {\bibfnamefont {R.}~\bibnamefont {Iida}}, \bibinfo {author}
  {\bibfnamefont {T.}~\bibnamefont {Shimura}}, \bibinfo {author} {\bibfnamefont
  {K.}~\bibnamefont {Kuroda}}, \bibinfo {author} {\bibfnamefont
  {H.}~\bibnamefont {Ueda}}, \bibinfo {author} {\bibfnamefont {Y.}~\bibnamefont
  {Ueda}}, \bibinfo {author} {\bibfnamefont {B.~A.}\ \bibnamefont {Ivanov}},
  \bibinfo {author} {\bibfnamefont {F.}~\bibnamefont {Nori}},\ and\ \bibinfo
  {author} {\bibfnamefont {M.}~\bibnamefont {Fiebig}},\ }\href
  {https://doi.org/10.1103/PhysRevLett.105.077402} {\bibfield  {journal}
  {\bibinfo  {journal} {Phys. Rev. Lett.}\ }\textbf {\bibinfo {volume} {105}},\
  \bibinfo {pages} {077402} (\bibinfo {year} {2010})}\BibitemShut {NoStop}%
\bibitem [{\citenamefont {Rubano}\ \emph {et~al.}(2010)\citenamefont {Rubano},
  \citenamefont {Satoh}, \citenamefont {Kimel}, \citenamefont {Kirilyuk},
  \citenamefont {Rasing},\ and\ \citenamefont {Fiebig}}]{rubano2010}%
  \BibitemOpen
  \bibfield  {author} {\bibinfo {author} {\bibfnamefont {A.}~\bibnamefont
  {Rubano}}, \bibinfo {author} {\bibfnamefont {T.}~\bibnamefont {Satoh}},
  \bibinfo {author} {\bibfnamefont {A.}~\bibnamefont {Kimel}}, \bibinfo
  {author} {\bibfnamefont {A.}~\bibnamefont {Kirilyuk}}, \bibinfo {author}
  {\bibfnamefont {T.}~\bibnamefont {Rasing}},\ and\ \bibinfo {author}
  {\bibfnamefont {M.}~\bibnamefont {Fiebig}},\ }\href
  {https://doi.org/10.1103/PhysRevB.82.174431} {\bibfield  {journal} {\bibinfo
  {journal} {Phys. Rev. B}\ }\textbf {\bibinfo {volume} {82}},\ \bibinfo
  {pages} {174431} (\bibinfo {year} {2010})}\BibitemShut {NoStop}%
\bibitem [{\citenamefont {Kampfrath}\ \emph {et~al.}(2011)\citenamefont
  {Kampfrath}, \citenamefont {Sell}, \citenamefont {Klatt}, \citenamefont
  {Pashkin}, \citenamefont {M\"ahrlein}, \citenamefont {Dekorsy}, \citenamefont
  {Wolf}, \citenamefont {Fiebig}, \citenamefont {Leitenstorfer},\ and\
  \citenamefont {Huber}}]{kampfrath2011}%
  \BibitemOpen
  \bibfield  {author} {\bibinfo {author} {\bibfnamefont {T.}~\bibnamefont
  {Kampfrath}}, \bibinfo {author} {\bibfnamefont {A.}~\bibnamefont {Sell}},
  \bibinfo {author} {\bibfnamefont {G.}~\bibnamefont {Klatt}}, \bibinfo
  {author} {\bibfnamefont {A.}~\bibnamefont {Pashkin}}, \bibinfo {author}
  {\bibfnamefont {S.}~\bibnamefont {M\"ahrlein}}, \bibinfo {author}
  {\bibfnamefont {T.}~\bibnamefont {Dekorsy}}, \bibinfo {author} {\bibfnamefont
  {M.}~\bibnamefont {Wolf}}, \bibinfo {author} {\bibfnamefont {M.}~\bibnamefont
  {Fiebig}}, \bibinfo {author} {\bibfnamefont {A.}~\bibnamefont
  {Leitenstorfer}},\ and\ \bibinfo {author} {\bibfnamefont {R.}~\bibnamefont
  {Huber}},\ }\href {https://doi.org/10.1038/nphoton.2010.259} {\bibfield
  {journal} {\bibinfo  {journal} {Nat. Photonics}\ }\textbf {\bibinfo {volume}
  {5}},\ \bibinfo {pages} {31} (\bibinfo {year} {2011})}\BibitemShut {NoStop}%
\bibitem [{\citenamefont {Kanda}\ \emph {et~al.}(2011)\citenamefont {Kanda},
  \citenamefont {Higuchi}, \citenamefont {Shimizu}, \citenamefont {Konishi},
  \citenamefont {Yoshioka},\ and\ \citenamefont {Kuwata-Gonokami}}]{kanda2011}%
  \BibitemOpen
  \bibfield  {author} {\bibinfo {author} {\bibfnamefont {N.}~\bibnamefont
  {Kanda}}, \bibinfo {author} {\bibfnamefont {T.}~\bibnamefont {Higuchi}},
  \bibinfo {author} {\bibfnamefont {H.}~\bibnamefont {Shimizu}}, \bibinfo
  {author} {\bibfnamefont {K.}~\bibnamefont {Konishi}}, \bibinfo {author}
  {\bibfnamefont {K.}~\bibnamefont {Yoshioka}},\ and\ \bibinfo {author}
  {\bibfnamefont {M.}~\bibnamefont {Kuwata-Gonokami}},\ }\href
  {https://doi.org/10.1038/ncomms1366} {\bibfield  {journal} {\bibinfo
  {journal} {Nat. Commun.}\ }\textbf {\bibinfo {volume} {2}},\ \bibinfo {pages}
  {362} (\bibinfo {year} {2011})}\BibitemShut {NoStop}%
\bibitem [{\citenamefont {Baierl}\ \emph {et~al.}(2016)\citenamefont {Baierl},
  \citenamefont {Mentink}, \citenamefont {Hohenleutner}, \citenamefont {Braun},
  \citenamefont {Do}, \citenamefont {Lange}, \citenamefont {Sell},
  \citenamefont {Fiebig}, \citenamefont {Woltersdorf}, \citenamefont
  {Kampfrath},\ and\ \citenamefont {Huber}}]{baierl2016}%
  \BibitemOpen
  \bibfield  {author} {\bibinfo {author} {\bibfnamefont {S.}~\bibnamefont
  {Baierl}}, \bibinfo {author} {\bibfnamefont {J.~H.}\ \bibnamefont {Mentink}},
  \bibinfo {author} {\bibfnamefont {M.}~\bibnamefont {Hohenleutner}}, \bibinfo
  {author} {\bibfnamefont {L.}~\bibnamefont {Braun}}, \bibinfo {author}
  {\bibfnamefont {T.-M.}\ \bibnamefont {Do}}, \bibinfo {author} {\bibfnamefont
  {C.}~\bibnamefont {Lange}}, \bibinfo {author} {\bibfnamefont
  {A.}~\bibnamefont {Sell}}, \bibinfo {author} {\bibfnamefont {M.}~\bibnamefont
  {Fiebig}}, \bibinfo {author} {\bibfnamefont {G.}~\bibnamefont {Woltersdorf}},
  \bibinfo {author} {\bibfnamefont {T.}~\bibnamefont {Kampfrath}},\ and\
  \bibinfo {author} {\bibfnamefont {R.}~\bibnamefont {Huber}},\ }\href
  {https://doi.org/10.1103/PhysRevLett.117.197201} {\bibfield  {journal}
  {\bibinfo  {journal} {Phys. Rev. Lett.}\ }\textbf {\bibinfo {volume} {117}},\
  \bibinfo {pages} {197201} (\bibinfo {year} {2016})}\BibitemShut {NoStop}%
\bibitem [{\citenamefont {Gumarilang}\ \emph {et~al.}(2024)\citenamefont
  {Gumarilang}, \citenamefont {Nawa},\ and\ \citenamefont
  {Nakamura}}]{gumarilang2024}%
  \BibitemOpen
  \bibfield  {author} {\bibinfo {author} {\bibfnamefont {A.}~\bibnamefont
  {Gumarilang}}, \bibinfo {author} {\bibfnamefont {K.}~\bibnamefont {Nawa}},\
  and\ \bibinfo {author} {\bibfnamefont {K.}~\bibnamefont {Nakamura}},\ }\href
  {https://doi.org/10.1016/j.jmmm.2024.172499} {\bibfield  {journal} {\bibinfo
  {journal} {J. Magn. Magn. Mater.}\ }\textbf {\bibinfo {volume} {610}},\
  \bibinfo {pages} {172499} (\bibinfo {year} {2024})}\BibitemShut {NoStop}%
\bibitem [{\citenamefont {Gribova}\ \emph
  {et~al.}(2026{\natexlab{b}})\citenamefont {Gribova}, \citenamefont
  {Zvezdin},\ and\ \citenamefont {Belotelov}}]{gribova2026prb}%
  \BibitemOpen
  \bibfield  {author} {\bibinfo {author} {\bibfnamefont {N.~I.}\ \bibnamefont
  {Gribova}}, \bibinfo {author} {\bibfnamefont {A.~K.}\ \bibnamefont
  {Zvezdin}},\ and\ \bibinfo {author} {\bibfnamefont {V.~I.}\ \bibnamefont
  {Belotelov}},\ }\href {https://doi.org/10.1103/jm9c-8tnf} {\bibfield
  {journal} {\bibinfo  {journal} {Phys. Rev. B}\ }\textbf {\bibinfo {volume}
  {113}},\ \bibinfo {pages} {134428} (\bibinfo {year}
  {2026}{\natexlab{b}})}\BibitemShut {NoStop}%
\bibitem [{\citenamefont {Dubrovin}\ \emph {et~al.}(2025)\citenamefont
  {Dubrovin}, \citenamefont {Kimel},\ and\ \citenamefont
  {Zvezdin}}]{dubrovin2025mnau}%
  \BibitemOpen
  \bibfield  {author} {\bibinfo {author} {\bibfnamefont {R.~M.}\ \bibnamefont
  {Dubrovin}}, \bibinfo {author} {\bibfnamefont {A.~V.}\ \bibnamefont
  {Kimel}},\ and\ \bibinfo {author} {\bibfnamefont {A.~K.}\ \bibnamefont
  {Zvezdin}},\ }\href {https://doi.org/10.1103/srqk-m8rx} {\bibfield  {journal}
  {\bibinfo  {journal} {Phys. Rev. B}\ }\textbf {\bibinfo {volume} {112}},\
  \bibinfo {pages} {064402} (\bibinfo {year} {2025})}\BibitemShut {NoStop}%
\bibitem [{\citenamefont {Dubrovin}\ \emph {et~al.}(2026)\citenamefont
  {Dubrovin}, \citenamefont {Gareeva}, \citenamefont {Kimel},\ and\
  \citenamefont {Zvezdin}}]{dubrovin2026cr}%
  \BibitemOpen
  \bibfield  {author} {\bibinfo {author} {\bibfnamefont {R.~M.}\ \bibnamefont
  {Dubrovin}}, \bibinfo {author} {\bibfnamefont {Z.~V.}\ \bibnamefont
  {Gareeva}}, \bibinfo {author} {\bibfnamefont {A.~V.}\ \bibnamefont {Kimel}},\
  and\ \bibinfo {author} {\bibfnamefont {A.~K.}\ \bibnamefont {Zvezdin}},\
  }\href {https://doi.org/10.1103/h1jw-jtnk} {\bibfield  {journal} {\bibinfo
  {journal} {Phys. Rev. B}\ }\textbf {\bibinfo {volume} {113}},\ \bibinfo
  {pages} {144408} (\bibinfo {year} {2026})}\BibitemShut {NoStop}%
\bibitem [{\citenamefont {Stremoukhov}\ \emph {et~al.}(2024)\citenamefont
  {Stremoukhov}, \citenamefont {Safin}, \citenamefont {Schippers},
  \citenamefont {Lavrijsen}, \citenamefont {Bal}, \citenamefont {Zeitler},
  \citenamefont {Sadovnikov}, \citenamefont {Kozlova}, \citenamefont {Ilkhchy},
  \citenamefont {Nikitov},\ and\ \citenamefont {Kirilyuk}}]{stremoukhov2024}%
  \BibitemOpen
  \bibfield  {author} {\bibinfo {author} {\bibfnamefont {P.}~\bibnamefont
  {Stremoukhov}}, \bibinfo {author} {\bibfnamefont {A.}~\bibnamefont {Safin}},
  \bibinfo {author} {\bibfnamefont {C.~F.}\ \bibnamefont {Schippers}}, \bibinfo
  {author} {\bibfnamefont {R.}~\bibnamefont {Lavrijsen}}, \bibinfo {author}
  {\bibfnamefont {M.}~\bibnamefont {Bal}}, \bibinfo {author} {\bibfnamefont
  {U.}~\bibnamefont {Zeitler}}, \bibinfo {author} {\bibfnamefont
  {A.}~\bibnamefont {Sadovnikov}}, \bibinfo {author} {\bibfnamefont
  {E.}~\bibnamefont {Kozlova}}, \bibinfo {author} {\bibfnamefont {K.~S.}\
  \bibnamefont {Ilkhchy}}, \bibinfo {author} {\bibfnamefont {S.}~\bibnamefont
  {Nikitov}},\ and\ \bibinfo {author} {\bibfnamefont {A.}~\bibnamefont
  {Kirilyuk}},\ }\href {https://doi.org/10.1016/j.rinp.2024.107377} {\bibfield
  {journal} {\bibinfo  {journal} {Results Phys.}\ }\textbf {\bibinfo {volume}
  {57}},\ \bibinfo {pages} {107377} (\bibinfo {year} {2024})}\BibitemShut
  {NoStop}%
\bibitem [{\citenamefont {Bossini}\ \emph {et~al.}(2021)\citenamefont
  {Bossini}, \citenamefont {Pancaldi}, \citenamefont {Soumah}, \citenamefont
  {Basini}, \citenamefont {Mertens}, \citenamefont {Cinchetti}, \citenamefont
  {Satoh}, \citenamefont {Gomonay},\ and\ \citenamefont
  {Bonetti}}]{bossini2021}%
  \BibitemOpen
  \bibfield  {author} {\bibinfo {author} {\bibfnamefont {D.}~\bibnamefont
  {Bossini}}, \bibinfo {author} {\bibfnamefont {M.}~\bibnamefont {Pancaldi}},
  \bibinfo {author} {\bibfnamefont {L.}~\bibnamefont {Soumah}}, \bibinfo
  {author} {\bibfnamefont {M.}~\bibnamefont {Basini}}, \bibinfo {author}
  {\bibfnamefont {F.}~\bibnamefont {Mertens}}, \bibinfo {author} {\bibfnamefont
  {M.}~\bibnamefont {Cinchetti}}, \bibinfo {author} {\bibfnamefont
  {T.}~\bibnamefont {Satoh}}, \bibinfo {author} {\bibfnamefont
  {O.}~\bibnamefont {Gomonay}},\ and\ \bibinfo {author} {\bibfnamefont
  {S.}~\bibnamefont {Bonetti}},\ }\href
  {https://doi.org/10.1103/PhysRevLett.127.077202} {\bibfield  {journal}
  {\bibinfo  {journal} {Phys. Rev. Lett.}\ }\textbf {\bibinfo {volume} {127}},\
  \bibinfo {pages} {077202} (\bibinfo {year} {2021})}\BibitemShut {NoStop}%
\bibitem [{\citenamefont {Gillmeister}\ \emph {et~al.}(2020)\citenamefont
  {Gillmeister}, \citenamefont {Gole{\v{z}}}, \citenamefont {Chiang},
  \citenamefont {Bittner}, \citenamefont {Pavlyukh}, \citenamefont {Berakdar},
  \citenamefont {Werner},\ and\ \citenamefont {Widdra}}]{gillmeister2020}%
  \BibitemOpen
  \bibfield  {author} {\bibinfo {author} {\bibfnamefont {K.}~\bibnamefont
  {Gillmeister}}, \bibinfo {author} {\bibfnamefont {D.}~\bibnamefont
  {Gole{\v{z}}}}, \bibinfo {author} {\bibfnamefont {C.-T.}\ \bibnamefont
  {Chiang}}, \bibinfo {author} {\bibfnamefont {N.}~\bibnamefont {Bittner}},
  \bibinfo {author} {\bibfnamefont {Y.}~\bibnamefont {Pavlyukh}}, \bibinfo
  {author} {\bibfnamefont {J.}~\bibnamefont {Berakdar}}, \bibinfo {author}
  {\bibfnamefont {P.}~\bibnamefont {Werner}},\ and\ \bibinfo {author}
  {\bibfnamefont {W.}~\bibnamefont {Widdra}},\ }\href
  {https://doi.org/10.1038/s41467-020-17925-8} {\bibfield  {journal} {\bibinfo
  {journal} {Nat. Commun.}\ }\textbf {\bibinfo {volume} {11}},\ \bibinfo
  {pages} {4095} (\bibinfo {year} {2020})}\BibitemShut {NoStop}%
\bibitem [{\citenamefont {Qiu}\ \emph {et~al.}(2021)\citenamefont {Qiu},
  \citenamefont {Zhou}, \citenamefont {Zhang}, \citenamefont {Wu},
  \citenamefont {Tian}, \citenamefont {Cheng}, \citenamefont {Mi},
  \citenamefont {Zhao}, \citenamefont {Zhang}, \citenamefont {Wu},
  \citenamefont {Jin}, \citenamefont {Chen},\ and\ \citenamefont
  {Wu}}]{qiu2021}%
  \BibitemOpen
  \bibfield  {author} {\bibinfo {author} {\bibfnamefont {H.}~\bibnamefont
  {Qiu}}, \bibinfo {author} {\bibfnamefont {L.}~\bibnamefont {Zhou}}, \bibinfo
  {author} {\bibfnamefont {C.}~\bibnamefont {Zhang}}, \bibinfo {author}
  {\bibfnamefont {J.}~\bibnamefont {Wu}}, \bibinfo {author} {\bibfnamefont
  {Y.}~\bibnamefont {Tian}}, \bibinfo {author} {\bibfnamefont {S.}~\bibnamefont
  {Cheng}}, \bibinfo {author} {\bibfnamefont {S.}~\bibnamefont {Mi}}, \bibinfo
  {author} {\bibfnamefont {H.}~\bibnamefont {Zhao}}, \bibinfo {author}
  {\bibfnamefont {Q.}~\bibnamefont {Zhang}}, \bibinfo {author} {\bibfnamefont
  {D.}~\bibnamefont {Wu}}, \bibinfo {author} {\bibfnamefont {B.}~\bibnamefont
  {Jin}}, \bibinfo {author} {\bibfnamefont {J.}~\bibnamefont {Chen}},\ and\
  \bibinfo {author} {\bibfnamefont {P.}~\bibnamefont {Wu}},\ }\href
  {https://doi.org/10.1038/s41567-020-01061-7} {\bibfield  {journal} {\bibinfo
  {journal} {Nat. Phys.}\ }\textbf {\bibinfo {volume} {17}},\ \bibinfo {pages}
  {388} (\bibinfo {year} {2021})}\BibitemShut {NoStop}%
\bibitem [{\citenamefont {Rongione}\ \emph {et~al.}(2023)\citenamefont
  {Rongione}, \citenamefont {Gueckstock}, \citenamefont {Mattern},
  \citenamefont {Gomonay}, \citenamefont {Meer}, \citenamefont {Schmitt},
  \citenamefont {Ramos}, \citenamefont {Kikkawa}, \citenamefont {Mi\v{c}ica},
  \citenamefont {Saitoh}, \citenamefont {Sinova}, \citenamefont {Jaffr\`es},
  \citenamefont {Mangeney}, \citenamefont {Goennenwein}, \citenamefont
  {Gepr\"ags}, \citenamefont {Kampfrath}, \citenamefont {Kl\"aui},
  \citenamefont {Bargheer}, \citenamefont {Seifert}, \citenamefont {Dhillon},\
  and\ \citenamefont {Lebrun}}]{rongione2023}%
  \BibitemOpen
  \bibfield  {author} {\bibinfo {author} {\bibfnamefont {E.}~\bibnamefont
  {Rongione}}, \bibinfo {author} {\bibfnamefont {O.}~\bibnamefont
  {Gueckstock}}, \bibinfo {author} {\bibfnamefont {M.}~\bibnamefont {Mattern}},
  \bibinfo {author} {\bibfnamefont {O.}~\bibnamefont {Gomonay}}, \bibinfo
  {author} {\bibfnamefont {H.}~\bibnamefont {Meer}}, \bibinfo {author}
  {\bibfnamefont {C.}~\bibnamefont {Schmitt}}, \bibinfo {author} {\bibfnamefont
  {R.}~\bibnamefont {Ramos}}, \bibinfo {author} {\bibfnamefont
  {T.}~\bibnamefont {Kikkawa}}, \bibinfo {author} {\bibfnamefont
  {M.}~\bibnamefont {Mi\v{c}ica}}, \bibinfo {author} {\bibfnamefont
  {E.}~\bibnamefont {Saitoh}}, \bibinfo {author} {\bibfnamefont
  {J.}~\bibnamefont {Sinova}}, \bibinfo {author} {\bibfnamefont
  {H.}~\bibnamefont {Jaffr\`es}}, \bibinfo {author} {\bibfnamefont
  {J.}~\bibnamefont {Mangeney}}, \bibinfo {author} {\bibfnamefont {S.~T.~B.}\
  \bibnamefont {Goennenwein}}, \bibinfo {author} {\bibfnamefont
  {S.}~\bibnamefont {Gepr\"ags}}, \bibinfo {author} {\bibfnamefont
  {T.}~\bibnamefont {Kampfrath}}, \bibinfo {author} {\bibfnamefont
  {M.}~\bibnamefont {Kl\"aui}}, \bibinfo {author} {\bibfnamefont
  {M.}~\bibnamefont {Bargheer}}, \bibinfo {author} {\bibfnamefont {T.~S.}\
  \bibnamefont {Seifert}}, \bibinfo {author} {\bibfnamefont {S.}~\bibnamefont
  {Dhillon}},\ and\ \bibinfo {author} {\bibfnamefont {R.}~\bibnamefont
  {Lebrun}},\ }\href {https://doi.org/10.1038/s41467-023-37509-6} {\bibfield
  {journal} {\bibinfo  {journal} {Nat. Commun.}\ }\textbf {\bibinfo {volume}
  {14}},\ \bibinfo {pages} {1818} (\bibinfo {year} {2023})}\BibitemShut
  {NoStop}%
\bibitem [{\citenamefont {Shi}\ \emph {et~al.}(2024)\citenamefont {Shi},
  \citenamefont {Wang}, \citenamefont {He}, \citenamefont {Huang},
  \citenamefont {Fu}, \citenamefont {Wang},\ and\ \citenamefont
  {Lu}}]{shi2024}%
  \BibitemOpen
  \bibfield  {author} {\bibinfo {author} {\bibfnamefont {W.}~\bibnamefont
  {Shi}}, \bibinfo {author} {\bibfnamefont {Y.}~\bibnamefont {Wang}}, \bibinfo
  {author} {\bibfnamefont {H.}~\bibnamefont {He}}, \bibinfo {author}
  {\bibfnamefont {Q.}~\bibnamefont {Huang}}, \bibinfo {author} {\bibfnamefont
  {Z.}~\bibnamefont {Fu}}, \bibinfo {author} {\bibfnamefont {J.}~\bibnamefont
  {Wang}},\ and\ \bibinfo {author} {\bibfnamefont {Y.}~\bibnamefont {Lu}},\
  }\href {https://doi.org/10.1063/5.0180625} {\bibfield  {journal} {\bibinfo
  {journal} {J. Appl. Phys.}\ }\textbf {\bibinfo {volume} {135}},\ \bibinfo
  {pages} {073901} (\bibinfo {year} {2024})}\BibitemShut {NoStop}%
\bibitem [{\citenamefont {Wang}\ \emph {et~al.}(2018)\citenamefont {Wang},
  \citenamefont {Kovalev}, \citenamefont {Awari}, \citenamefont {Chen},
  \citenamefont {Germanskiy}, \citenamefont {Green}, \citenamefont {Deinert},
  \citenamefont {Kampfrath}, \citenamefont {Milano},\ and\ \citenamefont
  {Gensch}}]{wang2018}%
  \BibitemOpen
  \bibfield  {author} {\bibinfo {author} {\bibfnamefont {Z.}~\bibnamefont
  {Wang}}, \bibinfo {author} {\bibfnamefont {S.}~\bibnamefont {Kovalev}},
  \bibinfo {author} {\bibfnamefont {N.}~\bibnamefont {Awari}}, \bibinfo
  {author} {\bibfnamefont {M.}~\bibnamefont {Chen}}, \bibinfo {author}
  {\bibfnamefont {S.}~\bibnamefont {Germanskiy}}, \bibinfo {author}
  {\bibfnamefont {B.}~\bibnamefont {Green}}, \bibinfo {author} {\bibfnamefont
  {J.-C.}\ \bibnamefont {Deinert}}, \bibinfo {author} {\bibfnamefont
  {T.}~\bibnamefont {Kampfrath}}, \bibinfo {author} {\bibfnamefont
  {J.}~\bibnamefont {Milano}},\ and\ \bibinfo {author} {\bibfnamefont
  {M.}~\bibnamefont {Gensch}},\ }\href {https://doi.org/10.1063/1.5031213}
  {\bibfield  {journal} {\bibinfo  {journal} {Appl. Phys. Lett.}\ }\textbf
  {\bibinfo {volume} {112}},\ \bibinfo {pages} {252404} (\bibinfo {year}
  {2018})}\BibitemShut {NoStop}%
\bibitem [{\citenamefont {Zvezdin}\ \emph {et~al.}(2020)\citenamefont
  {Zvezdin}, \citenamefont {Kimel}, \citenamefont {Plokhov},\ and\
  \citenamefont {Zvezdin}}]{zvezdin2020febo3}%
  \BibitemOpen
  \bibfield  {author} {\bibinfo {author} {\bibfnamefont {A.~K.}\ \bibnamefont
  {Zvezdin}}, \bibinfo {author} {\bibfnamefont {A.~V.}\ \bibnamefont {Kimel}},
  \bibinfo {author} {\bibfnamefont {D.~I.}\ \bibnamefont {Plokhov}},\ and\
  \bibinfo {author} {\bibfnamefont {K.~A.}\ \bibnamefont {Zvezdin}},\ }\href
  {https://doi.org/10.1134/S1063776120070195} {\bibfield  {journal} {\bibinfo
  {journal} {J. Exp. Theor. Phys.}\ }\textbf {\bibinfo {volume} {131}},\
  \bibinfo {pages} {130} (\bibinfo {year} {2020})}\BibitemShut {NoStop}%
\bibitem [{\citenamefont {Moriyama}\ \emph {et~al.}(2019)\citenamefont
  {Moriyama}, \citenamefont {Hayashi}, \citenamefont {Yamada}, \citenamefont
  {Shima}, \citenamefont {Ohya},\ and\ \citenamefont {Ono}}]{moriyama2019}%
  \BibitemOpen
  \bibfield  {author} {\bibinfo {author} {\bibfnamefont {T.}~\bibnamefont
  {Moriyama}}, \bibinfo {author} {\bibfnamefont {K.}~\bibnamefont {Hayashi}},
  \bibinfo {author} {\bibfnamefont {K.}~\bibnamefont {Yamada}}, \bibinfo
  {author} {\bibfnamefont {M.}~\bibnamefont {Shima}}, \bibinfo {author}
  {\bibfnamefont {Y.}~\bibnamefont {Ohya}},\ and\ \bibinfo {author}
  {\bibfnamefont {T.}~\bibnamefont {Ono}},\ }\href
  {https://doi.org/10.1103/PhysRevMaterials.3.051402} {\bibfield  {journal}
  {\bibinfo  {journal} {Phys. Rev. Mater.}\ }\textbf {\bibinfo {volume} {3}},\
  \bibinfo {pages} {051402} (\bibinfo {year} {2019})}\BibitemShut {NoStop}%
\bibitem [{\citenamefont {Rezende}\ \emph {et~al.}(2016)\citenamefont
  {Rezende}, \citenamefont {Rodr\'{i}guez-Su\'{a}rez},\ and\ \citenamefont
  {Azevedo}}]{rezende2016}%
  \BibitemOpen
  \bibfield  {author} {\bibinfo {author} {\bibfnamefont {S.~M.}\ \bibnamefont
  {Rezende}}, \bibinfo {author} {\bibfnamefont {R.~L.}\ \bibnamefont
  {Rodr\'{i}guez-Su\'{a}rez}},\ and\ \bibinfo {author} {\bibfnamefont
  {A.}~\bibnamefont {Azevedo}},\ }\href
  {https://doi.org/10.1103/PhysRevB.93.054412} {\bibfield  {journal} {\bibinfo
  {journal} {Phys. Rev. B}\ }\textbf {\bibinfo {volume} {93}},\ \bibinfo
  {pages} {054412} (\bibinfo {year} {2016})}\BibitemShut {NoStop}%
\bibitem [{\citenamefont {Noguchi}\ \emph {et~al.}(1999)\citenamefont
  {Noguchi}, \citenamefont {Uchino}, \citenamefont {Hikosaka}, \citenamefont
  {Atou}, \citenamefont {Kusaba}, \citenamefont {Fukuoka}, \citenamefont
  {Mashimo},\ and\ \citenamefont {Syono}}]{noguchi1999}%
  \BibitemOpen
  \bibfield  {author} {\bibinfo {author} {\bibfnamefont {Y.}~\bibnamefont
  {Noguchi}}, \bibinfo {author} {\bibfnamefont {M.}~\bibnamefont {Uchino}},
  \bibinfo {author} {\bibfnamefont {H.}~\bibnamefont {Hikosaka}}, \bibinfo
  {author} {\bibfnamefont {T.}~\bibnamefont {Atou}}, \bibinfo {author}
  {\bibfnamefont {K.}~\bibnamefont {Kusaba}}, \bibinfo {author} {\bibfnamefont
  {K.}~\bibnamefont {Fukuoka}}, \bibinfo {author} {\bibfnamefont
  {T.}~\bibnamefont {Mashimo}},\ and\ \bibinfo {author} {\bibfnamefont
  {Y.}~\bibnamefont {Syono}},\ }\href
  {https://doi.org/10.1016/S0022-3697(98)00296-0} {\bibfield  {journal}
  {\bibinfo  {journal} {J. Phys. Chem. Solids}\ }\textbf {\bibinfo {volume}
  {60}},\ \bibinfo {pages} {509} (\bibinfo {year} {1999})}\BibitemShut
  {NoStop}%
\bibitem [{\citenamefont {Cheetham}\ and\ \citenamefont
  {Hope}(1983)}]{cheetham1983}%
  \BibitemOpen
  \bibfield  {author} {\bibinfo {author} {\bibfnamefont {A.~K.}\ \bibnamefont
  {Cheetham}}\ and\ \bibinfo {author} {\bibfnamefont {D.~A.~O.}\ \bibnamefont
  {Hope}},\ }\href {https://doi.org/10.1103/PhysRevB.27.6964} {\bibfield
  {journal} {\bibinfo  {journal} {Phys. Rev. B}\ }\textbf {\bibinfo {volume}
  {27}},\ \bibinfo {pages} {6964} (\bibinfo {year} {1983})}\BibitemShut
  {NoStop}%
\bibitem [{\citenamefont {Khymyn}\ \emph {et~al.}(2017)\citenamefont {Khymyn},
  \citenamefont {Lisenkov}, \citenamefont {Tiberkevich}, \citenamefont
  {Ivanov},\ and\ \citenamefont {Slavin}}]{khymyn2017}%
  \BibitemOpen
  \bibfield  {author} {\bibinfo {author} {\bibfnamefont {R.}~\bibnamefont
  {Khymyn}}, \bibinfo {author} {\bibfnamefont {I.}~\bibnamefont {Lisenkov}},
  \bibinfo {author} {\bibfnamefont {V.}~\bibnamefont {Tiberkevich}}, \bibinfo
  {author} {\bibfnamefont {B.~A.}\ \bibnamefont {Ivanov}},\ and\ \bibinfo
  {author} {\bibfnamefont {A.}~\bibnamefont {Slavin}},\ }\href
  {https://doi.org/10.1038/srep43705} {\bibfield  {journal} {\bibinfo
  {journal} {Sci. Rep.}\ }\textbf {\bibinfo {volume} {7}},\ \bibinfo {pages}
  {43705} (\bibinfo {year} {2017})}\BibitemShut {NoStop}%
\bibitem [{\citenamefont {Moriyama}\ \emph {et~al.}(2020)\citenamefont
  {Moriyama}, \citenamefont {Hayashi}, \citenamefont {Yamada}, \citenamefont
  {Shima}, \citenamefont {Ohya}, \citenamefont {Tserkovnyak},\ and\
  \citenamefont {Ono}}]{moriyama2020}%
  \BibitemOpen
  \bibfield  {author} {\bibinfo {author} {\bibfnamefont {T.}~\bibnamefont
  {Moriyama}}, \bibinfo {author} {\bibfnamefont {K.}~\bibnamefont {Hayashi}},
  \bibinfo {author} {\bibfnamefont {K.}~\bibnamefont {Yamada}}, \bibinfo
  {author} {\bibfnamefont {M.}~\bibnamefont {Shima}}, \bibinfo {author}
  {\bibfnamefont {Y.}~\bibnamefont {Ohya}}, \bibinfo {author} {\bibfnamefont
  {Y.}~\bibnamefont {Tserkovnyak}},\ and\ \bibinfo {author} {\bibfnamefont
  {T.}~\bibnamefont {Ono}},\ }\href
  {https://doi.org/10.1103/PhysRevB.101.060402} {\bibfield  {journal} {\bibinfo
   {journal} {Phys. Rev. B}\ }\textbf {\bibinfo {volume} {101}},\ \bibinfo
  {pages} {060402} (\bibinfo {year} {2020})}\BibitemShut {NoStop}%
\end{thebibliography}%


\begin{thebibliography}{8}%
\makeatletter
\providecommand \@ifxundefined [1]{%
 \@ifx{#1\undefined}
}%
\providecommand \@ifnum [1]{%
 \ifnum #1\expandafter \@firstoftwo
 \else \expandafter \@secondoftwo
 \fi
}%
\providecommand \@ifx [1]{%
 \ifx #1\expandafter \@firstoftwo
 \else \expandafter \@secondoftwo
 \fi
}%
\providecommand \natexlab [1]{#1}%
\providecommand \enquote  [1]{``#1''}%
\providecommand \bibnamefont  [1]{#1}%
\providecommand \bibfnamefont [1]{#1}%
\providecommand \citenamefont [1]{#1}%
\providecommand \href@noop [0]{\@secondoftwo}%
\providecommand \href [0]{\begingroup \@sanitize@url \@href}%
\providecommand \@href[1]{\@@startlink{#1}\@@href}%
\providecommand \@@href[1]{\endgroup#1\@@endlink}%
\providecommand \@sanitize@url [0]{\catcode `\\12\catcode `\$12\catcode
  `\&12\catcode `\#12\catcode `\^12\catcode `\_12\catcode `\%12\relax}%
\providecommand \@@startlink[1]{}%
\providecommand \@@endlink[0]{}%
\providecommand \url  [0]{\begingroup\@sanitize@url \@url }%
\providecommand \@url [1]{\endgroup\@href {#1}{\urlprefix }}%
\providecommand \urlprefix  [0]{URL }%
\providecommand \Eprint [0]{\href }%
\providecommand \doibase [0]{https://doi.org/}%
\providecommand \selectlanguage [0]{\@gobble}%
\providecommand \bibinfo  [0]{\@secondoftwo}%
\providecommand \bibfield  [0]{\@secondoftwo}%
\providecommand \translation [1]{[#1]}%
\providecommand \BibitemOpen [0]{}%
\providecommand \bibitemStop [0]{}%
\providecommand \bibitemNoStop [0]{.\EOS\space}%
\providecommand \EOS [0]{\spacefactor3000\relax}%
\providecommand \BibitemShut  [1]{\csname bibitem#1\endcsname}%
\let\auto@bib@innerbib\@empty
\bibitem [{\citenamefont {Shull}\ \emph {et~al.}(1951)\citenamefont {Shull},
  \citenamefont {Strauser},\ and\ \citenamefont {Wollan}}]{shull1951}%
  \BibitemOpen
  \bibfield  {author} {\bibinfo {author} {\bibfnamefont {C.~G.}\ \bibnamefont
  {Shull}}, \bibinfo {author} {\bibfnamefont {W.~A.}\ \bibnamefont
  {Strauser}},\ and\ \bibinfo {author} {\bibfnamefont {E.~O.}\ \bibnamefont
  {Wollan}},\ }\href {https://doi.org/10.1103/PhysRev.83.333} {\bibfield
  {journal} {\bibinfo  {journal} {Phys. Rev.}\ }\textbf {\bibinfo {volume}
  {83}},\ \bibinfo {pages} {333} (\bibinfo {year} {1951})}\BibitemShut
  {NoStop}%
\bibitem [{\citenamefont {Roth}(1960)}]{roth1960}%
  \BibitemOpen
  \bibfield  {author} {\bibinfo {author} {\bibfnamefont {W.~L.}\ \bibnamefont
  {Roth}},\ }\href {https://doi.org/10.1063/1.1735486} {\bibfield  {journal}
  {\bibinfo  {journal} {J. Appl. Phys.}\ }\textbf {\bibinfo {volume} {31}},\
  \bibinfo {pages} {2000} (\bibinfo {year} {1960})}\BibitemShut {NoStop}%
\bibitem [{\citenamefont {Pomjakushin}(2024)}]{pomjakushin2024}%
  \BibitemOpen
  \bibfield  {author} {\bibinfo {author} {\bibfnamefont {V.}~\bibnamefont
  {Pomjakushin}},\ }\href {https://doi.org/10.1107/S205252062400756X}
  {\bibfield  {journal} {\bibinfo  {journal} {Acta Crystallogr. B}\ }\textbf
  {\bibinfo {volume} {80}},\ \bibinfo {pages} {385} (\bibinfo {year}
  {2024})}\BibitemShut {NoStop}%
\bibitem [{\citenamefont {Turov}\ \emph {et~al.}(2001)\citenamefont {Turov},
  \citenamefont {Kolchanov}, \citenamefont {Men'shenin}, \citenamefont
  {Mirsaev},\ and\ \citenamefont {Nikolaev}}]{turov2001}%
  \BibitemOpen
  \bibfield  {author} {\bibinfo {author} {\bibfnamefont {E.~A.}\ \bibnamefont
  {Turov}}, \bibinfo {author} {\bibfnamefont {A.~V.}\ \bibnamefont
  {Kolchanov}}, \bibinfo {author} {\bibfnamefont {V.~V.}\ \bibnamefont
  {Men'shenin}}, \bibinfo {author} {\bibfnamefont {I.~F.}\ \bibnamefont
  {Mirsaev}},\ and\ \bibinfo {author} {\bibfnamefont {V.~V.}\ \bibnamefont
  {Nikolaev}},\ }\href
  {https://www.imp.uran.ru/?q=ru/content/simmetriya-i-fizicheskie-svoystva-antiferromagnetikov}
  {\emph {\bibinfo {title} {Symmetry and Physical Properties of
  Antiferromagnets}}}\ (\bibinfo  {publisher} {Fizmatlit},\ \bibinfo {address}
  {Moscow},\ \bibinfo {year} {2001})\BibitemShut {NoStop}%
\bibitem [{\citenamefont {Dubrovin}\ \emph {et~al.}(2026)\citenamefont
  {Dubrovin}, \citenamefont {Gareeva}, \citenamefont {Kimel},\ and\
  \citenamefont {Zvezdin}}]{dubrovin2026cr}%
  \BibitemOpen
  \bibfield  {author} {\bibinfo {author} {\bibfnamefont {R.~M.}\ \bibnamefont
  {Dubrovin}}, \bibinfo {author} {\bibfnamefont {Z.~V.}\ \bibnamefont
  {Gareeva}}, \bibinfo {author} {\bibfnamefont {A.~V.}\ \bibnamefont {Kimel}},\
  and\ \bibinfo {author} {\bibfnamefont {A.~K.}\ \bibnamefont {Zvezdin}},\
  }\href {https://doi.org/10.1103/h1jw-jtnk} {\bibfield  {journal} {\bibinfo
  {journal} {Phys. Rev. B}\ }\textbf {\bibinfo {volume} {113}},\ \bibinfo
  {pages} {144408} (\bibinfo {year} {2026})}\BibitemShut {NoStop}%
\bibitem [{\citenamefont {Zvezdin}\ \emph {et~al.}(2020)\citenamefont
  {Zvezdin}, \citenamefont {Kimel}, \citenamefont {Plokhov},\ and\
  \citenamefont {Zvezdin}}]{zvezdin2020febo3}%
  \BibitemOpen
  \bibfield  {author} {\bibinfo {author} {\bibfnamefont {A.~K.}\ \bibnamefont
  {Zvezdin}}, \bibinfo {author} {\bibfnamefont {A.~V.}\ \bibnamefont {Kimel}},
  \bibinfo {author} {\bibfnamefont {D.~I.}\ \bibnamefont {Plokhov}},\ and\
  \bibinfo {author} {\bibfnamefont {K.~A.}\ \bibnamefont {Zvezdin}},\ }\href
  {https://doi.org/10.1134/S1063776120070195} {\bibfield  {journal} {\bibinfo
  {journal} {J. Exp. Theor. Phys.}\ }\textbf {\bibinfo {volume} {131}},\
  \bibinfo {pages} {130} (\bibinfo {year} {2020})}\BibitemShut {NoStop}%
\bibitem [{\citenamefont {Moriyama}\ \emph {et~al.}(2019)\citenamefont
  {Moriyama}, \citenamefont {Hayashi}, \citenamefont {Yamada}, \citenamefont
  {Shima}, \citenamefont {Ohya},\ and\ \citenamefont {Ono}}]{moriyama2019}%
  \BibitemOpen
  \bibfield  {author} {\bibinfo {author} {\bibfnamefont {T.}~\bibnamefont
  {Moriyama}}, \bibinfo {author} {\bibfnamefont {K.}~\bibnamefont {Hayashi}},
  \bibinfo {author} {\bibfnamefont {K.}~\bibnamefont {Yamada}}, \bibinfo
  {author} {\bibfnamefont {M.}~\bibnamefont {Shima}}, \bibinfo {author}
  {\bibfnamefont {Y.}~\bibnamefont {Ohya}},\ and\ \bibinfo {author}
  {\bibfnamefont {T.}~\bibnamefont {Ono}},\ }\href
  {https://doi.org/10.1103/PhysRevMaterials.3.051402} {\bibfield  {journal}
  {\bibinfo  {journal} {Phys. Rev. Mater.}\ }\textbf {\bibinfo {volume} {3}},\
  \bibinfo {pages} {051402} (\bibinfo {year} {2019})}\BibitemShut {NoStop}%
\bibitem [{\citenamefont {Moriyama}\ \emph {et~al.}(2020)\citenamefont
  {Moriyama}, \citenamefont {Hayashi}, \citenamefont {Yamada}, \citenamefont
  {Shima}, \citenamefont {Ohya}, \citenamefont {Tserkovnyak},\ and\
  \citenamefont {Ono}}]{moriyama2020}%
  \BibitemOpen
  \bibfield  {author} {\bibinfo {author} {\bibfnamefont {T.}~\bibnamefont
  {Moriyama}}, \bibinfo {author} {\bibfnamefont {K.}~\bibnamefont {Hayashi}},
  \bibinfo {author} {\bibfnamefont {K.}~\bibnamefont {Yamada}}, \bibinfo
  {author} {\bibfnamefont {M.}~\bibnamefont {Shima}}, \bibinfo {author}
  {\bibfnamefont {Y.}~\bibnamefont {Ohya}}, \bibinfo {author} {\bibfnamefont
  {Y.}~\bibnamefont {Tserkovnyak}},\ and\ \bibinfo {author} {\bibfnamefont
  {T.}~\bibnamefont {Ono}},\ }\href
  {https://doi.org/10.1103/PhysRevB.101.060402} {\bibfield  {journal} {\bibinfo
   {journal} {Phys. Rev. B}\ }\textbf {\bibinfo {volume} {101}},\ \bibinfo
  {pages} {060402} (\bibinfo {year} {2020})}\BibitemShut {NoStop}%
\end{thebibliography}%


\begin{thebibliography}{0}%
\makeatletter
\providecommand \@ifxundefined [1]{%
 \@ifx{#1\undefined}
}%
\providecommand \@ifnum [1]{%
 \ifnum #1\expandafter \@firstoftwo
 \else \expandafter \@secondoftwo
 \fi
}%
\providecommand \@ifx [1]{%
 \ifx #1\expandafter \@firstoftwo
 \else \expandafter \@secondoftwo
 \fi
}%
\providecommand \natexlab [1]{#1}%
\providecommand \enquote  [1]{``#1''}%
\providecommand \bibnamefont  [1]{#1}%
\providecommand \bibfnamefont [1]{#1}%
\providecommand \citenamefont [1]{#1}%
\providecommand \href@noop [0]{\@secondoftwo}%
\providecommand \href [0]{\begingroup \@sanitize@url \@href}%
\providecommand \@href[1]{\@@startlink{#1}\@@href}%
\providecommand \@@href[1]{\endgroup#1\@@endlink}%
\providecommand \@sanitize@url [0]{\catcode `\\12\catcode `\$12\catcode
  `\&12\catcode `\#12\catcode `\^12\catcode `\_12\catcode `\%12\relax}%
\providecommand \@@startlink[1]{}%
\providecommand \@@endlink[0]{}%
\providecommand \url  [0]{\begingroup\@sanitize@url \@url }%
\providecommand \@url [1]{\endgroup\@href {#1}{\urlprefix }}%
\providecommand \urlprefix  [0]{URL }%
\providecommand \Eprint [0]{\href }%
\providecommand \doibase [0]{https://doi.org/}%
\providecommand \selectlanguage [0]{\@gobble}%
\providecommand \bibinfo  [0]{\@secondoftwo}%
\providecommand \bibfield  [0]{\@secondoftwo}%
\providecommand \translation [1]{[#1]}%
\providecommand \BibitemOpen [0]{}%
\providecommand \bibitemStop [0]{}%
\providecommand \bibitemNoStop [0]{.\EOS\space}%
\providecommand \EOS [0]{\spacefactor3000\relax}%
\providecommand \BibitemShut  [1]{\csname bibitem#1\endcsname}%
\let\auto@bib@innerbib\@empty
\end{thebibliography}%
\end{document}